\documentclass[10pt,journal,compsoc]{IEEEtran}

\newif\ifanonymous
\anonymousfalse

\usepackage[nocompress]{cite}
\usepackage{amsmath,amssymb,amsfonts}
\usepackage{graphicx}
\usepackage{textcomp}
\usepackage{xcolor}
\usepackage[hyphens]{url}  % lets long URLs in references break at hyphens
\usepackage{enumitem}
\usepackage{xspace}
\usepackage{listings}
\usepackage{tabularx}
\usepackage{booktabs}
\usepackage{multirow}
\usepackage{tikz}
\usetikzlibrary{arrows.meta,positioning,calc}
\usepackage{pgfplots}
\usepgfplotslibrary{groupplots}
\pgfplotsset{compat=1.17}
\usepackage{float}
\floatstyle{ruled}
\newfloat{algorithm}{t}{loa}
\floatname{algorithm}{Algorithm}
\newcommand{\kw}[1]{\textbf{#1}}

\definecolor{nlKeyword}{rgb}{0.12,0.18,0.55}
\definecolor{nlComment}{rgb}{0.42,0.46,0.50}
\definecolor{nlLeak}{rgb}{0.72,0.10,0.12}
\definecolor{nlFix}{rgb}{0.04,0.43,0.27}
\definecolor{nlLine}{gray}{0.60}
\definecolor{nlRule}{gray}{0.75}
\lstdefinestyle{netlifeC}{%
  language=C,
  basicstyle=\scriptsize\ttfamily,
  keywordstyle=\color{nlKeyword}\bfseries,
  commentstyle=\color{nlComment}\itshape,
  numbers=left,
  numberstyle=\tiny\color{nlLine},
  numbersep=7pt,
  frame=tb,
  framerule=0.7pt,
  rulecolor=\color{nlRule},
  aboveskip=3pt,
  belowskip=1pt,
  xleftmargin=1.4em,
  columns=fixed,
  basewidth=0.48em,
  keepspaces=true,
  showstringspaces=false,
  breaklines=false,
  escapeinside={(*@}{@*)},
}
\lstdefinestyle{netlifeSpec}{%
  basicstyle=\scriptsize\ttfamily,
  stringstyle=\color{nlKeyword},
  frame=tb,
  framerule=0.7pt,
  rulecolor=\color{nlRule},
  aboveskip=3pt,
  belowskip=1pt,
  columns=fixed,
  basewidth=0.5em,
  keepspaces=true,
  showstringspaces=false,
  morestring=[b]",
}

\newcommand*{\tool}{{\textsc{NetLife}}\xspace}
\newif\ifmarkrevisions
\markrevisionsfalse
\ifmarkrevisions
  \newcommand{\revcolor}{\color{blue}}
\else
  \newcommand{\revcolor}{}
\fi
\newcommand{\rev}[1]{\begingroup\revcolor #1\endgroup}
\newenvironment{revised}{\par\revcolor}{\par}
\def\BibTeX{{\rm B\kern-.05em{\sc i\kern-.025em b}\kern-.08em
T\kern-.1667em\lower.7ex\hbox{E}\kern-.125emX}}
\begin{document}

\title{\tool: Detecting Resource Lifetime Bugs in Long-Running IoT Software}

% ---- Authors ----
% Compsoc journals put affiliations in an itemized first-page footnote.
% TODO: add IEEE membership grades (\IEEEmembership{Member,~IEEE}) and mark
% the corresponding author if required.
\ifanonymous
\author{Anonymous Authors}
\else
\author{Xueli~Sun, Shuangxiang~Kan, Weibei~Fan, and Zhenjiang~Dong% <-this % stops a space
\IEEEcompsocitemizethanks{%
\IEEEcompsocthanksitem X. Sun is with the College of Internet of Things,
Nanjing University of Posts and Telecommunications, Nanjing 210003, China.\protect\\
E-mail: sunxueli@njupt.edu.cn
\IEEEcompsocthanksitem S. Kan is with the School of Computing and Information
Systems, Singapore Management University, Singapore 188065.\protect\\
E-mail: sxkan@smu.edu.sg (corresponding author)
\IEEEcompsocthanksitem W. Fan and Z. Dong are with the College of Computer,
Nanjing University of Posts and Telecommunications, Nanjing 210003, China.}% <-this % stops an unwanted space
}
\fi

% Running heads: journal name on even pages, short author/title on odd pages.
\ifanonymous
\markboth{IEEE Transactions on Dependable and Secure Computing}%
{Anonymous: \tool: Detecting Resource Lifetime Bugs in Long-Running IoT Software}
\else
\markboth{IEEE Transactions on Dependable and Secure Computing}%
{Sun \MakeLowercase{\textit{et al.}}: \tool: Detecting Resource Lifetime Bugs in Long-Running IoT Software}
\fi

% Compsoc journals typeset the abstract and index terms in the title area.
\IEEEtitleabstractindextext{%
\begin{abstract}
Long-running IoT software repeatedly exercises failure and recovery paths while managing resources drawn from bounded memory, descriptor tables, packet pools, and RTOS objects. Lifetime errors on these paths can accumulate into resource exhaustion and service unavailability. Detection at scale is difficult because \rev{IoT code is hard to build for analysis, manages resource kinds that existing analyzers do not model, and wraps resource operations in project-defined helpers}. We present \tool, a build-free resource-lifetime analyzer for C and C++ IoT software. \tool encodes heterogeneous resource semantics in reusable contracts, infers project-level acquire, release, and ownership-sink summaries, and tracks resource obligations over control-flow graphs with failure-aware path refinement. An LLM verifier then reviews the resulting candidates to reduce false positives. Across 20 production projects, \tool discovers \rev{45} previously unknown lifetime bugs; \rev{40} of these bugs have been fixed or merged\rev{, and one has been assigned a CVE identifier}. Ablation results show that resource contracts and acquire/release summaries provide detection coverage, while ownership-sink summaries, path refinement, and LLM verification reduce false positives and verification cost. \rev{Runtime case studies on five of these bugs show that they can exhaust bounded resources and block recovery.}
\end{abstract}

}

\maketitle
\IEEEdisplaynontitleabstractindextext
\IEEEpeerreviewmaketitle

% Compsoc journals raise the first section heading into the title area and
% open the paper with a drop cap.
\IEEEraisesectionheading{\section{Introduction}\label{sec:intro}}

\IEEEPARstart{I}{oT} devices and edge gateways are long-running networked systems that often operate for months or years without operator intervention. During that time, their software repeatedly allocates and releases heap objects, sockets, file descriptors, packet buffers, protocol control blocks, RTOS objects, and driver handles. These resources are commonly drawn from bounded memory regions, descriptor tables, or fixed-size pools. A lifetime error that loses one object on a timeout, retry, or reconnection path may therefore accumulate until new connections fail, recovery stops, or the device must be rebooted. Double releases and stale uses can instead corrupt later network operations. Prior firmware studies have shown how difficult it is to expose reliability and security faults in software that combines long deployments, complex stacks, and device-specific environments~\cite{costin2014firmware,firmadyne,p2im,halucinator,fuzzware}. Resource lifetime is thus not merely a local memory-safety concern: in IoT systems, it directly affects sustained connectivity and service availability.

\begin{revised}
These defects often lie on partial-initialization and error paths, and finding them statically is difficult because of how IoT software is built and what it manages. First, the code is hard to build for analysis. Many projects need a cross-compiler, a board package, generated configuration, and a vendor SDK before a compilation database or an intermediate representation can be produced, which puts analyzers that depend on a build out of reach for much of this code. Second, many of the resources at stake are not the ones existing analyzers model. Besides heap memory and POSIX descriptors, a repository uses lwIP packet buffers, FreeRTOS primitives, and vendor SDK objects, whose APIs disagree on whether the handle is returned or written through an output argument, on which value indicates failure, and on which operation discharges the obligation. Third, these operations are wrapped in SDK helpers, while queues, registries, callbacks, and device fields move resources beyond the acquiring function. These wrappers must be resolved from unbuilt source, for resource kinds without standard models, and often for helpers with few call sites. Missing a transfer produces a false leak; assuming one too eagerly hides a real one.
\end{revised}

Existing techniques address parts of this problem but do not combine these requirements. General-purpose static analyzers and code-query systems detect standard memory and resource errors, but \rev{many of them need a working build, and} their standard models often do not capture heterogeneous IoT API conventions or resource effects hidden behind project abstractions~\cite{engler2001bugs,chou2001oserrors,heine2003leak,xie2005leak,cherem2007leak,saber,bessey2010billion,clangsa,infer,codeql,cppcheck}. Dynamic testing, emulation, and re-hosting observe concrete failures, but must first reach the relevant error path and may not reveal a leak until a bounded pool is exhausted~\cite{firmadyne,p2im,halucinator,fuzzware}. \rev{Recent systems obtain project-specific resource semantics in other ways. Some mine release rules from patches or large code corpora~\cite{aphp,rok}, which presupposes a fix history or many existing uses of an API. Others ask a language model which functions acquire and release resources and pass the answer to a static analysis~\cite{inferroi,memhint}. RepoAudit lets a model agent explore the repository directly~\cite{repoaudit}, so its time and token cost grows with the code it reads. These limitations call for an analysis that works on unbuilt source, covers resource kinds beyond heap memory and descriptors, and derives project-specific semantics from the project's own code.}

This paper presents \tool, a \rev{build-free} resource-lifetime analyzer for C and C++ IoT software. \rev{It analyzes source files directly, without building the project.} \tool starts from reusable resource contracts for \rev{six platforms: POSIX, lwIP, FreeRTOS, Zephyr, ThreadX, and Contiki-NG}. Each contract identifies the resource kind, acquire and release APIs, handle location, and acquisition-success predicate. To model resource operations implemented by SDK helpers and layered abstractions, \tool analyzes the project source and iteratively infers acquire, release, and ownership-sink summaries from these contracts. It then combines the platform contracts with the inferred summaries to track resource obligations over statement-level control-flow graphs (CFGs). The analysis refines outgoing edges using each acquisition's success predicate, so a failed call creates no obligation while a resource acquired before a later error remains active. From the resulting states, \tool emits candidates for unreleased resources and locks, double releases, uses after release, owned overwrites, and repeated acquisitions in loops. Finally, an LLM verifier reviews each candidate together with the complete function body and removes false positives. This pipeline assigns bug discovery to static analysis and uses the model only for candidate verification.

We evaluate \tool against three existing analyzers on 20 production IoT, embedded, and edge-network projects. \tool discovers \rev{45} previously unknown lifetime bugs\rev{, and it covers more of the bugs validated in this study, with fewer false positives, than the three baselines}. We report all \rev{45} bugs to the project developers; \rev{40} have been fixed by the project maintainers\rev{, and one has been assigned a CVE identifier (CVE-2026-15892)}. Our ablation study shows that resource contracts and acquire/release summaries determine detection coverage, ownership-sink summaries and path refinement reduce the number of static candidates, and LLM verification removes residual false positives. We also conduct \rev{runtime} case studies on \rev{five} representative network-facing bugs. The results show that \rev{repeated failures exhaust descriptor, TLS-session, or kernel-heap capacity and that a single failure can leave stale state that prevents the service from recovering}.

In summary, our contributions are as follows:
\begin{itemize}[leftmargin=*]
\item We present \tool, a build-free framework for detecting resource lifetime bugs in long-running C and C++ IoT software, covering memory objects, descriptors, network-stack resources, RTOS objects, and locks.
\item \rev{\tool derives the resource effects of project-defined functions from a small set of platform contracts and tracks resource obligations along failure paths, which lets it handle heterogeneous API conventions and resources hidden behind project abstractions without a build.} \rev{An} LLM verifier reduces residual false positives without introducing findings.
\item We evaluate \tool on 20 production IoT projects, discovering \rev{45} previously unknown lifetime bugs, \rev{40} of which have been fixed \rev{and one of which has been assigned a CVE identifier}. An ablation study quantifies the contribution of each component, while \rev{runtime} case studies show that representative bugs can exhaust critical resources and prevent service recovery.
\end{itemize}

\section{Background}
\label{sec:background}

\noindent\rev{\textbf{IoT software.}}
Internet of Things (IoT) software connects sensors, controllers, and gateways to networks, and increasingly carries the traffic and control decisions of homes, vehicles, factories, and public infrastructure. Unlike server or desktop software, it runs on devices that are deployed at scale, operate for months or years without operator intervention, and cannot easily be restarted, inspected, or patched once in the field. Studies of deployed firmware report a broad range of defects in such software, including memory-safety errors, mishandled malformed input, concurrency faults, peripheral misuse, and configuration mistakes~\cite{costin2014firmware,firmadyne,p2im,halucinator,fuzzware}. Among these, defects whose effect accumulates across executions are particularly consequential. A device with bounded memory, descriptor tables, and object pools has no operator to reclaim what its software fails to release, so an error that is harmless in a single run can eventually leave the device unable to serve requests or recover from a failure. Exposing such defects before deployment is therefore essential to sustained IoT service availability.

\noindent\rev{\textbf{Resource lifetime bugs.}}
Resource lifetime bugs are a class of defects with exactly that accumulating character. IoT software continuously acquires and releases heap objects, descriptors, packet buffers, protocol control blocks, RTOS objects, and locks. Each successful acquisition places an \emph{obligation} on the acquiring code, which must either release the resource or transfer ownership to another holder, such as the caller, a longer-lived object, or an asynchronous queue that releases it later. An obligation left outstanding when execution reaches a function exit is a leak; discharging one twice is a double release; using a resource after its obligation has been discharged is a use after release. Tracking these obligations in IoT code is difficult for two reasons: platform APIs disagree on where an acquired handle appears and on what indicates a successful acquisition, and projects routinely wrap those primitives in their own helpers, queues, and registries, so the operation that creates or discharges an obligation is often project-defined rather than documented.

\noindent\rev{\textbf{Threat model.}}
\rev{We consider lifetime bugs on failure paths that a device takes repeatedly while it is in service. Such a path may be triggered by the environment, for example an unreliable network, a peer timeout, an I/O error, or memory pressure. It may also be triggered by a remote adversary who can send traffic to the device and open or abort connections, but who cannot execute code on it and has no physical access. In both cases the consequence is the same: each traversal of the path loses a bounded resource until the pool is exhausted and the service becomes unavailable, while a double release or a use after release may corrupt memory. Adversaries who already execute code on the device, and hardware faults, are out of scope.}

\section{Motivating Example}
\label{sec:example}

Figure~\ref{fig:esp-https-tls} summarizes the relevant helper semantics and the vulnerable control flow in ESP-IDF's HTTPS server. The bug was confirmed and fixed by the ESP-IDF developers (Issue \#18776)~\cite{espidf18776}. After accepting a client socket, \texttt{httpd\_ssl\_open()} creates a TLS object (lines 17--19) and performs the server-side handshake (lines 21--23). A handshake failure follows the \texttt{fail} path and deletes the object (lines 36--38). After a successful handshake, the function allocates a transport context (line 25); on success, it stores the TLS object in that context and registers \texttt{httpd\_ssl\_close()} with the HTTPD session (lines 31--34). The session then owns the context, and its close callback releases both objects. The bug occurs when the transport-context allocation fails: the return at line 28 bypasses both the cleanup and the callback registration.

\begin{figure}[!b]
\begin{lstlisting}[style=netlifeC,firstnumber=1]
/* Relevant project helpers (simplified) */
esp_tls_t *esp_tls_init(void) {
    tls = calloc(...); ...; return tls;
}
void esp_tls_server_session_delete(esp_tls_t *tls) {
    esp_mbedtls_server_session_delete(tls);
}
void esp_mbedtls_server_session_delete(esp_tls_t *tls) {
    ...; free(tls);
}
void httpd_sess_set_transport_ctx(..., void *ctx, free_fn) {
    session->transport_ctx = ctx;
    session->free_transport_ctx = free_fn;
}

/* Vulnerable control flow in httpd_ssl_open() */
tls = esp_tls_init();              /* create TLS object */
if (!tls)
    return ESP_ERR_NO_MEM;

ret = esp_tls_server_session_create(cfg, sockfd, tls);
if (ret != 0)
    goto fail;                     /* fail: deletes tls */

transport_ctx = calloc(1, sizeof(*transport_ctx));
if (!transport_ctx) {
    dispatch_tls_error(...);
    return ESP_ERR_NO_MEM;         (*@\textcolor{nlLeak}{\itshape\bfseries/* tls leaked */}@*)
}

transport_ctx->tls = tls;          /* attach TLS to context */
httpd_sess_set_transport_ctx(      /* hand context to HTTPD */
    server, sockfd, transport_ctx, httpd_ssl_close);
return ESP_OK;

fail:
    esp_tls_server_session_delete(tls);   /* release */
    return ESP_FAIL;
\end{lstlisting}
\caption{Simplified source evidence and vulnerable control flow for the ESP-IDF HTTPS TLS-session leak. Failure before session registration bypasses both local and callback-based cleanup.}
\label{fig:esp-https-tls}
\end{figure}

\noindent\textbf{Why this bug matters.} This is more than a lost pointer to a small heap object. By line 25, the server has already allocated and initialized the TLS session, including its cryptographic and handshake state. The trigger also coincides with memory pressure: the expensive TLS state has been created, but the subsequent, smaller allocation fails. Repeated or concurrent connection attempts can therefore create a feedback loop in which low memory enters the leaking path, the leaked sessions further reduce available memory, and later HTTPS connections become increasingly likely to fail. The visible consequence is service degradation on a long-running device.

\noindent\textbf{Why existing analyzers struggle.} A generic checker must first recognize that \texttt{esp\_tls\_init()} acquires a resource and that the project-specific call at line 37 releases it, which holds only through a chain of two deletion wrappers; rules centered on standard lifetime APIs may miss this relation (e.g., Cppcheck~\cite{cppcheck}). It must then distinguish the valid handling required on each path: initialization failure creates no obligation, handshake failure reaches local cleanup, and successful registration transfers cleanup responsibility through a callback. Checking only for a post-handling call does not fully capture these alternatives (e.g., APHP~\cite{aphp}). Finally, the checker must determine that the return at line 28 occurs before either release or transfer. Repository-context reasoning can help infer these relations (e.g., RepoAudit~\cite{repoaudit}), but must still distinguish the callback-mediated handoff from an ordinary store or argument use. Otherwise, reporting every return without a local delete flags the valid success path, whereas treating every escape as a transfer suppresses the real leak.

\noindent\textbf{How \tool detects the bug.} \tool first inspects the project helper definitions\rev{, because their names do not reveal their resource effects}. Lines 2--3 show that \texttt{esp\_tls\_init()} returns an object allocated by \texttt{calloc()}; lines 5--10 show the input \texttt{tls} reaching \texttt{free()} through two wrapper layers, which the summary inference composes to a fixed point; and lines 11--14 show session registration storing both the context and its cleanup callback. These definitions let \tool interpret line 17 as TLS acquisition, line 37 as TLS release, and lines 31--33 as ownership transfer. It then follows \texttt{tls} along each branch: lines 18--19 create no live resource when initialization fails; lines 21--23 reach the cleanup at lines 36--38 when the handshake fails; and lines 31--33 transfer cleanup responsibility before the successful return. In contrast, lines 25--28 return after TLS creation but before either release or transfer. \tool therefore reports line 28 as a potential TLS leak. The LLM verifier retains the report because that path contains no cleanup or ownership transfer.

\section{\tool Design and Implementation}
\label{sec:method}

\subsection{Overview}
\label{subsec:overview}

\begin{figure*}
    \centering
    \includegraphics[width=0.95\linewidth]{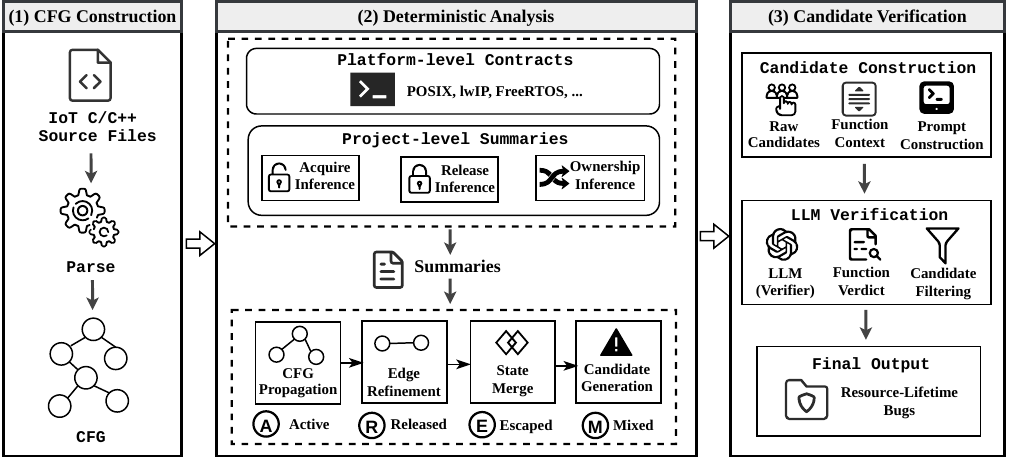}
    \caption{The workflow of \tool.}
\label{fig:overview}
\end{figure*}

% IoT network software combines POSIX descriptors, network-stack objects, RTOS primitives, and project-defined handles in the same codebase. Although these resources share an acquire--use--release discipline, their APIs disagree on where a handle is returned, how success is reported, and when ownership moves to another component. Their operations are also hidden behind SDK helpers, queues, and device-specific abstractions. Accurate analysis therefore requires a unified representation of resource creation, failure, release, and ownership transfer across these heterogeneous interfaces.

Figure~\ref{fig:overview} presents the workflow of \tool. Its C/C++ source front end extracts functions and constructs a statement-level control-flow graph (CFG) for each function. Reusable IoT resource contracts provide the initial acquire, release, handle, and success semantics (Section~\ref{subsec:specs}). From these contracts and the project source, resource summary inference identifies project-defined functions that acquire, release, or accept ownership of a resource and propagates the summaries through layers of helpers (Section~\ref{subsec:wrappers}). Failure-aware obligation analysis then combines the contracts and inferred summaries to track each resource along the CFG, refining outgoing edges according to the corresponding API success condition (Section~\ref{subsec:resource}). Candidate generation emits candidates for reachable exits or uses that violate the resulting obligations (Section~\ref{subsec:candidates}). Each candidate records the resource, acquisition site, and relevant exit or use. Finally, the language-model (LLM) verifier removes candidates contradicted by the complete function body but cannot introduce new candidates (Section~\ref{subsec:fp}).

\subsection{IoT Resource Contracts}
\label{subsec:specs}

\tool uses resource contracts to translate heterogeneous IoT API conventions into a common resource-obligation model. The contracts provide the initial semantics for project-level summary inference and resource-state tracking. A contract specifies when an API creates an obligation and how that obligation is discharged. We write it as
\begin{equation}
C=\langle k,A,\lambda,\phi,R,\rho\rangle ,
\label{eq:contract}
\end{equation}
where $k$ is the resource kind, $A$ and $R$ are the acquire and release APIs, $\lambda$ identifies the program value carrying the resource handle, $\phi$ is the acquisition-success predicate, and $\rho$ identifies the released argument. The handle location $\lambda$ may be the call return, an output argument, or an existing argument for lock operations. Figure~\ref{fig:pbuf-spec} instantiates this contract for lwIP packet buffers.

\begin{figure}[t]
\centering
\footnotesize
\renewcommand{\arraystretch}{1.12}
\setlength{\tabcolsep}{5pt}
\begin{tabularx}{0.75\columnwidth}{@{}lX@{}}
\toprule
\textbf{Contract field} & \textbf{lwIP packet-buffer semantics} \\
\midrule
Resource kind $k$ & \texttt{lwip\_pbuf} \\
Acquire APIs $A$ &
\begin{tabular}[t]{@{}l@{}}
\texttt{pbuf\_alloc}\\
\texttt{pbuf\_alloc\_reference}\\
\texttt{pbuf\_clone}
\end{tabular} \\
Handle $\lambda$ & return value $p$ \\
Success $\phi$ & $p \neq \texttt{NULL}$ \\
Release API $R$ & \texttt{pbuf\_free} \\
Released argument $\rho$ & argument 0 \\
\bottomrule
\end{tabularx}
\caption{Instantiation of the resource contract for lwIP packet buffers.}
\label{fig:pbuf-spec}
\end{figure}

The handle location and success predicate are essential for IoT APIs. For example, \texttt{pbuf\_alloc()} returns a nullable packet buffer, \texttt{socket()} returns a non-negative descriptor, and \texttt{xTaskCreate()} writes a task handle through an output argument while returning a nonzero status on success. API names alone cannot distinguish the task handle from the status returned by \texttt{xTaskCreate()}. In contrast, Eq.~\eqref{eq:contract} tells \tool both which program value carries the obligation and which CFG edge represents a failed acquisition.
For example, the POSIX contract maps \texttt{socket()} to its returned descriptor $fd$, with $\phi(fd)\equiv fd\geq0$, while the lwIP contract uses $\phi(p)\equiv p\neq\texttt{NULL}$ for the pointer returned by \texttt{pbuf\_alloc()}. Locks use the same abstraction: a successful take operation creates an obligation that a matching give operation must discharge.

Resource kinds prevent an unrelated cleanup call from satisfying an obligation. A \texttt{FILE *} returned by \texttt{fopen()}, for example, is not released by \texttt{close()}, even though \texttt{close()} is valid for descriptors and sockets. \tool therefore applies a release only when both the API and resource kind match. A single contract may list several equivalent operations, such as \texttt{close()} and \texttt{closesocket()}, without changing the data-flow engine.

\begin{revised}
Many RTOSes and SDKs provide their own heap interface in place of the C library allocator and name it after the C library functions, as in \texttt{rt\_malloc()} and \texttt{rt\_free()} in RT-Thread or \texttt{kmm\_malloc()} and \texttt{kmm\_free()} in TizenRT. These functions manage a private heap and do not call \texttt{malloc()}, so their effects cannot be derived from the POSIX contract. \tool therefore includes one name-based contract for this convention. A function whose name ends with the name of a C library allocation function, such as \texttt{malloc} or \texttt{calloc}, is treated as returning heap memory that is valid when non-null, and a function whose name ends in \texttt{free} is treated as releasing its first argument. An explicit contract or an inferred summary for the same function takes precedence. This convention lets \tool analyze a platform's allocator without a contract written for that platform.
\end{revised}

\subsection{Project-Level Resource Summary Inference}
\label{subsec:wrappers}

\tool obtains resource semantics at two levels. At the platform level, it uses reusable resource contracts, such as those for POSIX, lwIP, and FreeRTOS. We encode each contract once from the platform's documented API semantics, recording the resource kind, acquisition and release operations, handle location, and acquisition-success predicate. \rev{A contract is written once per platform and applies to every project built on that platform; Table~\ref{tab:contracts} lists the contracts used in our evaluation.}

At the project level, IoT code often hides platform primitives behind SDK helpers and layered abstractions. For example, a project may create network buffers or RTOS objects through helper functions, release them through layered cleanup routines, or transfer them to asynchronous queues and registries. To recover these project-specific resource effects, \tool analyzes the project source code and infers three classes of function summaries.

\textit{Acquire summaries.}
A function receives an acquire summary for resource kind $k$ when a reachable return directly returns a known kind-$k$ acquisition or returns a local handle that remains \textsc{active}. This is a may-acquire rule: callers conservatively track the returned handle, while a caller-side failure check can remove the obligation. For example, a helper that returns \texttt{pbuf\_alloc(...)} inherits the \texttt{lwip\_pbuf} acquire effect even if its name contains no allocation keyword.

\textit{Release summaries.}
A function receives a release summary for parameter $p$ and kind $k$ only when $p$, possibly through a cast or simple alias, reaches a matching release on every reachable exit. This must-release rule prevents a conditional helper such as \texttt{if (flag) pbuf\_free(p)} from being treated as unconditional cleanup. The distinction matters because applying a release summary at a caller removes its obligation; an optimistic summary would hide a real IoT leak.

\textit{Ownership-sink summaries.}
An ownership sink is a function that accepts ownership of a resource parameter. A function receives an ownership-sink summary for parameter $p$ only when the transfer holds on every reachable exit. The transfer may store $p$ in a longer-lived device field, global, queue, or registry, or forward it to an already inferred ownership sink. For example, a helper that stores $p$ in \texttt{queue->pending[]} is an ownership sink, whereas one that only reads $p$ is not. A temporary store in a local aggregate is also not considered an ownership transfer unless the aggregate subsequently escapes.

Let $\operatorname{Exit}(f)$ be the reachable exits of function $f$, let $i$ denote a formal-parameter index, and let $k$ denote a resource kind. The sets $\Sigma_A$, $\Sigma_R$, and $\Sigma_S$ collect acquire, release, and ownership-sink summaries, respectively. At an exit $e$, $\operatorname{return}_e(k,\textsc{active})$ means that $f$ returns an owned, unreleased kind-$k$ resource; $\operatorname{released}_e(i,k)$ means that the kind-$k$ resource received through parameter $i$ has been released; and $\operatorname{transferred}_e(i)$ means that ownership of parameter $i$ has been transferred. The inference conditions are
\begin{equation}
\begin{aligned}
(f,k)\in\Sigma_A
  &\Leftarrow \exists e\in\operatorname{Exit}(f):
      \operatorname{return}_e(k,\textsc{active}),\\
(f,i,k)\in\Sigma_R
  &\Leftarrow \forall e\in\operatorname{Exit}(f):
      \operatorname{released}_e(i,k),\\
(f,i)\in\Sigma_S
  &\Leftarrow \forall e\in\operatorname{Exit}(f):
      \operatorname{transferred}_e(i).
\end{aligned}
\label{eq:summaries}
\end{equation}
Equation~\eqref{eq:summaries} exposes the deliberate asymmetry: acquisition is a may fact, whereas release and ownership-sink effects are must facts. The latter two summaries suppress a caller obligation and are therefore inferred only from behavior common to every reachable exit.

IoT SDKs often contain several helper layers between application code and a platform primitive. For example, an application packet factory may call a device helper that eventually invokes \texttt{pbuf\_alloc()}. \tool therefore computes each summary class to a fixed point, as shown in Algorithm~\ref{alg:infer}. Summaries discovered in one round become available when analyzing the next layer. Let $\mathcal{C}$ denote the set of platform contracts. The semantic set used for resource tracking is
\begin{equation}
\mathcal{C}^*=\mathcal{C}\oplus\Sigma_A\oplus\Sigma_R\oplus\Sigma_S ,
\label{eq:augmented}
\end{equation}
where $\oplus$ adds the inferred function effects to the semantic lookup used for resource tracking.
The lifetime analysis therefore handles a project helper through its inferred summary in the same way that it handles a platform primitive through its contract.

\rev{Summary inference itself} is structural rather than name based. It follows direct calls, casts, simple aliases, and common stores, so a reader function is not mistaken for a release and a local array is not mistaken for a persistent queue. All project functions are collected before inference, allowing a helper defined in one source file to summarize a call in another. A summary for a file-local \texttt{static} function is restricted to its translation unit, preventing an unrelated same-named function from inheriting the effect. In Algorithm~\ref{alg:infer}, $F$ is the set of project functions, and the class index $c\in\{A,R,S\}$ selects acquire, release, or ownership-sink inference. The operator $\operatorname{visible}(\mathcal{C}\oplus\Sigma_c,f)$ produces $\mathcal{C}_f$, the contracts and summaries visible to $f$, while $\operatorname{infer}_c$ applies the corresponding condition in Eq.~\eqref{eq:summaries}; $\Sigma_{\mathrm{old}}$ records the summary set at the start of an iteration.

\begin{revised}
The three classes are computed independently: each loop consults the platform contracts and the summaries of its own class. Release inference only looks for release operations applied to a parameter, and ownership-sink inference only looks for stores and calls that transfer a parameter, so neither depends on another class. Acquire inference decides whether a returned handle is still \textsc{active} from the platform contracts and the acquire summaries found so far; it does not consult inferred release or ownership-sink summaries. A helper that passes a resource to a project-defined release or sink function and then returns the same handle therefore still receives an acquire summary. This is consistent with the may-acquire rule, because an acquire summary can only add an obligation at a caller and never discharges one. Each $\Sigma_c$ only grows and is bounded by the number of functions, parameters, and resource kinds, so every loop terminates.
\end{revised}

\begin{algorithm}[t]
\caption{Project-level resource-summary inference}
\label{alg:infer}
\footnotesize
\begin{tabbing}
\quad\=\quad\=\quad\=\kill
\kw{Input:} project functions $F$, platform contracts $\mathcal{C}$ \\
\kw{Output:} acquire, release, and ownership-sink summaries $\Sigma$ \\[2pt]
\kw{for each} class $c \in \{A,R,S\}$ \kw{do} \\
\> $\Sigma_c \gets \emptyset$ \\
\> \kw{repeat} \\
\> \> $\Sigma_{\mathrm{old}} \gets \Sigma_c$ \\
\> \> \kw{for each} $f \in F$ \kw{do} \\
\> \> \> $\mathcal{C}_f \gets \operatorname{visible}(\mathcal{C} \oplus \Sigma_c,f)$ \\
\> \> \> $\Sigma_c \gets \Sigma_c \cup \operatorname{infer}_c(f,\mathcal{C}_f)$ \\
\> \kw{until} $\Sigma_c = \Sigma_{\mathrm{old}}$ \\
$\Sigma \gets \Sigma_A \cup \Sigma_R \cup \Sigma_S$
\end{tabbing}
\end{algorithm}

\subsection{Failure-Aware Obligation Analysis}
\label{subsec:resource}

IoT lifetime defects often occur during partial initialization, connection setup, packet processing, or recovery. A failed acquisition creates no obligation, whereas a successful acquisition followed by a later error return may leak a scarce descriptor, packet buffer, or RTOS object. Lexical acquire/release matching cannot distinguish these cases.

\tool performs forward data-flow analysis over each statement-level CFG. We denote the abstract environment by $E$; for a tracked handle $h$, it records
\begin{equation}
\begin{aligned}
E(h)&=\langle k,q,\ell,a\rangle,\\
q&\in\{\textsc{active},\textsc{released},
          \textsc{escaped},\textsc{mixed}\},
\end{aligned}
\label{eq:state}
\end{equation}
where $k$ is the resource kind, $q$ is the ownership state, and $(\ell,a)$ records the acquisition line and API. \textsc{Active} means the current function still owns the resource; \textsc{released} records matching cleanup; \textsc{escaped} records an ownership transfer to another scope; and \textsc{mixed} retains the constituent ownership alternatives from conflicting incoming paths.

State-transfer functions are instantiated from $\mathcal{C}^*$. A successful acquisition assigns \textsc{active} to the handle identified by $\lambda$. A kind-matched cleanup changes \textsc{active} to \textsc{released}. Returning an active handle, storing it in a field, global, or output pointer, or passing it to an inferred ownership sink changes it to \textsc{escaped}. Let $\bot$ denote the absence of a tracked resource. The core transitions are
\begin{equation}
\begin{aligned}
\bot &\xrightarrow{\mathrm{acquire}} \textsc{active},\\
\textsc{active} &\xrightarrow{\mathrm{release}} \textsc{released},\\
\textsc{active} &\xrightarrow{\mathrm{transfer}} \textsc{escaped}.
\end{aligned}
\label{eq:transitions}
\end{equation}
Simple assignments create aliases to the same abstract resource. Replacing a definitely active handle before release or transfer records the lost obligation before updating the environment.

The analysis refines CFG edges using the success predicate in the resource contract. Let $T_{\epsilon}(E)(h)$ denote the state of $h$ obtained by refining the post-call environment $E$ along an outgoing CFG edge $\epsilon$. For an acquisition governed by $\phi$, the obligation exists only on edges compatible with $\phi$:
\begin{equation}
T_{\epsilon}(E)(h)=
\begin{cases}
E(h), & \epsilon\models\phi,\\
\bot, & \epsilon\models\neg\phi,
\end{cases}
\label{eq:edge}
\end{equation}
where $\epsilon\models\phi$ means that the edge condition satisfies the acquisition-success predicate; on the failure edge, $\bot$ indicates that the call created no resource. The implementation recognizes null checks for pointer resources, negative checks for descriptors, zero or nonzero RTOS status checks, and saved status values for output-parameter acquisitions. It also handles common inline forms such as \texttt{if ((p = pbuf\_alloc(...)) == NULL)}.

In Fig.~\ref{fig:esp-https-tls}, the \texttt{!tls} edge removes the obligation created by \texttt{esp\_tls\_init()}, because that call returned no object. After a successful initialization, however, \texttt{tls} remains \textsc{active}; the later \texttt{!transport\_ctx} check removes only the failed \texttt{calloc()} acquisition. The active TLS obligation therefore reaches the highlighted return. Guarded cleanup such as \texttt{if (p) pbuf\_free(p)} is handled by the same edge refinement.

For two ownership states $q_1$ and $q_2$ reaching the same CFG node, the abstract join operator $\sqcup$ retains equal states and maps conflicting states to \textsc{mixed}:
\begin{equation}
q_1\sqcup q_2=
\begin{cases}
q_1, & q_1=q_2,\\
\textsc{mixed}, & \text{otherwise}.
\end{cases}
\label{eq:join}
\end{equation}
Thus, cleanup on one predecessor does not erase an active alternative from another. Immutable states and an idempotent merge allow the worklist solver to converge in the presence of IoT polling and retry loops. The analysis refines common success checks but does not retain complete path formulas; it is an edge-refined data-flow analysis rather than full symbolic execution.

\subsection{Candidate Generation}
\label{subsec:candidates}

\tool derives five data-flow candidate classes from the final node states:
\begin{itemize}[leftmargin=*,nosep]
\item \textbf{Unreleased resource:} an \textsc{active} alternative reaches a function exit without cleanup or transfer.
\item \textbf{Double release:} a release is applied to a handle that is definitely \textsc{released} at that statement.
\item \textbf{Use after release:} a definitely released handle is dereferenced, indexed, passed to another call, or returned.
\item \textbf{Owned overwrite:} a definitely active handle is replaced before its obligation is discharged.
\item \textbf{Unreleased lock:} a successful lock acquisition reaches an exit while still active.
\end{itemize}

These conditions cover both memory objects and scarce IoT resources such as descriptors, packet buffers, tasks, and synchronization primitives. For the motivating bug in Fig.~\ref{fig:esp-https-tls}, the active \texttt{tls} state at the highlighted return produces one unreleased-resource candidate tied to the \texttt{esp\_tls\_init()} acquisition.

IoT packet handlers and reconnect routines often execute indefinitely, so losing one object per iteration can exhaust a fixed-size pool even when the containing function never returns. \tool therefore adds one loop-specific candidate class: if a loop acquires a handle and contains no matching release for that handle, it emits an acquire-in-loop candidate. This structural check complements the five data-flow classes because the containing function may never reach an exit.

Several exits may expose the same underlying omission. \tool deduplicates such candidates by resource kind, canonical handle, and acquisition site, retaining one representative exit. A double release or use-after-release is reported only for a definite \textsc{released} state; a \textsc{mixed} state remains a possible leak but is not promoted to a definite invalid use. These choices keep each report tied to a concrete IoT resource operation rather than emitting one warning per CFG exit.

\subsection{LLM Verification}
\label{subsec:fp}

\begin{figure}[t]
\centering
\revcolor
\footnotesize
\setlength{\fboxsep}{5pt}
\fbox{\parbox{\dimexpr\columnwidth-2\fboxsep-2\fboxrule\relax}{%
\textbf{Instructions.}
You validate candidate resource-lifetime bugs. Inspect only the supplied function and candidate records. Decide whether at least one candidate describes a real reachable resource-lifetime defect in this function. A real defect requires an acquired resource to remain owned on a reachable path, or a genuine double release, use-after-release, lost handle, or unreleased lock. Treat ownership transfer, returned ownership, failed acquisition, and infeasible paths as false positives. Return concise JSON with keys verdict (\texttt{true\_bug}, \texttt{false\_positive}, or \texttt{uncertain}) and reason.\par
\vspace{4pt}{\color{black!40}\hrule height 0.3pt}\vspace{4pt}
\textbf{Input.}\par\vspace{1pt}
\begin{tabularx}{\linewidth}{@{}>{\ttfamily}l@{\hspace{7pt}}>{\raggedright\arraybackslash}X@{}}
File: & $\langle$source file$\rangle$ \\
Function: & $\langle$function name$\rangle$ \\
Candidates: & $\langle$JSON list; each record gives the defect class, line, variable, acquisition line, API call, and detail$\rangle$ \\
Source function: & $\langle$complete function body$\rangle$
\end{tabularx}}}
\caption{Simplified template of the verifier prompt.}
\label{fig:prompt}
\end{figure}

The static analysis focuses on source-level patterns that remain reliable across heterogeneous IoT codebases. It tracks simple aliases and common field, global, output-parameter, and queue transfers, but not arbitrary callback ownership, nested containers, reference counting, or concurrent ownership transfer. Residual candidates may therefore depend on macro-selected implementations or framework conventions outside the analyzed function.

For each function $f$ with candidate set $B_f$, \tool constructs a prompt
\[
P_f=\langle I,M_f,B_f,\operatorname{src}(f)\rangle.
\]
Here, $I$ contains the verification rules, $M_f$ identifies the \rev{file and function}, and $\operatorname{src}(f)$ is the complete function body. Each candidate in $B_f$ records its defect class, resource variable, acquisition API and line, and relevant exit or use. The verifier considers only this context. It rejects candidates explained by failed acquisition, infeasible paths, returned ownership, or ownership transfer, and retains candidates supported by a reachable lifetime violation. \rev{Figure~\ref{fig:prompt} shows a simplified template of the prompt.}

\rev{The verifier returns one verdict per function, \texttt{true\_bug}, \texttt{false\_positive}, or \texttt{uncertain}, with a brief rationale. It is asked whether at least one candidate in $B_f$ describes a real defect, so a \texttt{false\_positive} verdict removes all candidates of $f$. Any other verdict, including \texttt{uncertain} and a reply that cannot be parsed, retains all of them.} The verifier cannot add findings. Section~\ref{subsec:setup} gives the model configuration. Manual validation of retained candidates is used only for evaluation and developer reporting, not in the automated pipeline.

\section{Evaluation}
\label{sec:eval}

In this section, we evaluate \tool on 20 real-world IoT projects and compare it with three existing analyzers. We then analyze the reported bugs, ablate the main components, and finally test whether representative bugs cause observable runtime failures.
% TODO: restore with the TDSC artifact link.
% Our artifact is available at \url{https://anonymous.4open.science/r/NetLife-artifact-INFOCOM-F176}.

\subsection{Experimental Setup}
\label{subsec:setup}

\noindent\textbf{Dataset.}
We evaluate \tool on 20 real-world C/C++ IoT, embedded, and edge-network projects. These projects cover RTOS kernels, network stacks, MQTT implementations, TLS libraries, device SDKs, and edge components. We pin one revision per project and exclude test, documentation, example, sample, and demo directories. Table~\ref{tab:tool-comparison} lists the projects, analyzed revisions, source lines, and GitHub stars.

\noindent\textbf{Baselines.}
We compare \tool with three analyzers that represent complementary approaches to lifetime-bug detection:
\begin{itemize}[leftmargin=*]
\item \textbf{Cppcheck}~\cite{cppcheck} is a widely used general-purpose static analyzer for C and C++ code. Its built-in diagnostics cover memory and resource lifetime errors.
\item \textbf{APHP}~\cite{aphp} detects missing post-handling operations after API calls. Such missing operations include absent cleanup calls and therefore directly overlap with the lifetime obligations targeted by \tool.
\item \textbf{RepoAudit}~\cite{repoaudit} combines symbolic analysis with language-model reasoning to detect C/C++ memory leaks. It represents an LLM-assisted, path-sensitive approach closest to \tool's static-analysis-plus-verification pipeline.
\end{itemize}

\noindent\textbf{Implementation.}
\tool is implemented in Python~3 using the tree-sitter C and C++ parsers and analyzes source trees without requiring a successful build. Its core lifetime analysis is intraprocedural, augmented with inferred acquire, release, and ownership-sink summaries for project-defined functions. Both \tool's verifier and RepoAudit use \texttt{gpt-5.4-mini} with temperature~1.

\noindent\rev{\textbf{Resource Contracts.}}
\rev{Table~\ref{tab:contracts} lists the resource contracts used in the evaluation. They cover six platforms, 17 resource kinds, and four lock kinds, with 40 acquire APIs and 21 release APIs in total. Each contract is a short record of seven to nine lines, and the six contract files together contain 237 lines. We drafted the contracts with the help of a language model and verified each of them manually against the public API documentation of its platform. They name only platform APIs; functions defined by a project are handled by summary inference. Platform allocators that follow the C library naming convention, such as those of RT-Thread and TizenRT, need no contract (Section~\ref{subsec:specs}).}

\begin{table}[!t]
\centering
\revcolor
\caption{Resource contracts used in the evaluation. Acq. and Rel. count acquire and release APIs; Locks counts lock kinds.}
\label{tab:contracts}
\footnotesize
\setlength{\tabcolsep}{3pt}
\begin{tabularx}{\columnwidth}{@{}l>{\raggedright\arraybackslash}Xccc@{}}
\toprule
Platform & Resource kinds & Acq. & Rel. & Locks \\
\midrule
POSIX      & heap memory, file stream, file descriptor, socket & 16 & 5 & 1 \\
lwIP       & pbuf, netbuf, TCP PCB, socket                      & 8  & 6 & -- \\
FreeRTOS   & queue, task, timer                                 & 5  & 4 & 1 \\
Zephyr     & kernel heap, \texttt{net\_buf}                     & 7  & 2 & -- \\
ThreadX    & byte pool, block pool                              & 2  & 2 & 2 \\
Contiki-NG & \texttt{memb} pool, \texttt{queuebuf}              & 2  & 2 & -- \\
\midrule
Naming convention & heap memory & \multicolumn{2}{c}{by suffix} & -- \\
\midrule
\textbf{Total} & \textbf{17 kinds on 6 platforms} & \textbf{40} & \textbf{21} & \textbf{4} \\
\bottomrule
\end{tabularx}
\end{table}

\begin{table*}[!t]
\centering
\caption{Results of \tool and three baselines on 20 real-world projects. Version is the analyzed revision, LoC counts physical C/C++ source lines, and Stars is the rounded GitHub count on July 30, 2026. Times are in minutes and token counts are in millions.}
\label{tab:tool-comparison}
\scriptsize
\setlength{\tabcolsep}{1.5pt}
\renewcommand{\arraystretch}{0.98}
\resizebox{0.9\textwidth}{!}{%
\begin{tabular}{@{}lccccccccccccc@{}}
\toprule
\multirow{2}{*}{Project} & \multirow{2}{*}{Version} & \multirow{2}{*}{LoC} & \multirow{2}{*}{Stars} & \multicolumn{2}{c}{Cppcheck} & \multicolumn{2}{c}{APHP} & \multicolumn{3}{c}{RepoAudit} & \multicolumn{3}{c}{\tool} \\
\cmidrule(lr){5-6}\cmidrule(lr){7-8}\cmidrule(lr){9-11}\cmidrule(lr){12-14}
& & & & TP/FP/\rev{Missed} & Time & TP/FP/\rev{Missed} & Time & TP/FP/\rev{Missed} & Time & Tokens & TP/FP/\rev{Missed} & Time & Tokens \\
\midrule
RIOT & \texttt{2ce4fdf} & 1.93M & 5.8K & 1/4/2 & 0.40 & 0/21/3 & 0.32 & 0/44/3 & 7.10 & 1.13 & 3/0/0 & 0.96 & 0.08 \\
Zephyr & \texttt{2c47d45} & 3.36M & 16.1K & 0/8/2 & 10.90 & 0/13/2 & 0.36 & 0/53/2 & 23.90 & 1.76 & 2/0/0 & 4.60 & 0.07 \\
FreeRTOS-Kernel & \texttt{49cec3e} & 346K & 4.4K & 0/0/2 & 0.11 & 1/1/1 & 0.08 & 1/14/1 & 7.40 & 0.37 & 2/0/0 & 0.17 & 0.02 \\
RT-Thread & \texttt{f12485a} & 11.70M & 12.1K & 0/3/3 & 5.10 & 0/36/3 & 2.80 & 0/92/3 & 127.20 & 5.93 & 3/0/0 & 7.00 & 0.45 \\
ThreadX & \texttt{b91b03b} & 792K & 3.5K & 0/0/3 & 0.25 & 0/1/3 & 0.15 & 1/17/2 & 1.90 & 0.54 & 3/0/0 & 0.51 & 0.05 \\
Contiki-NG & \texttt{69a7e26} & 356K & 1.5K & 0/1/2 & 0.27 & 0/0/2 & 0.12 & 0/11/2 & 12.00 & 0.49 & 2/0/0 & 0.27 & 0.02 \\
ESP-IDF & \texttt{fa8039b} & 4.42M & 18.6K & 0/12/3 & 1.40 & 0/78/3 & 3.10 & 2/222/1 & 19.20 & 10.73 & 3/1/0 & 11.30 & 0.26 \\
 mosquitto & \texttt{0e89f0e} & 79.8K & 11.1K & 0/1/1 & 3.10 & 0/12/1 & 1.90 & 0/52/1 & 14.50 & 3.67 & 1/0/0 & 0.43 & 0.07 \\
paho.mqtt.c & \texttt{4a939dd} & 31.2K & 2.3K & 0/0/4 & 0.49 & 1/30/3 & 1.70 & 3/72/1 & 11.90 & 3.65 & 4/0/0 & 1.18 & 0.26 \\
wolfSSL & \texttt{38a4143} & 1.88M & 2.9K & 1/5/3 & 25.10 & 0/12/4 & 0.99 & 0/14/4 & 37.60 & 1.32 & 4/0/0 & 0.65 & 0.21 \\
azure-iot-sdk-c & \texttt{fa6ad5d} & 89.0K & 620 & 0/0/1 & 0.09 & 1/26/0 & 0.94 & 0/63/1 & 1047.60 & 17.55 & 1/0/0 & 2.50 & 0.53 \\
CycloneDDS & \texttt{8425e2e} & 249K & 1.3K & \rev{0/2/0} & 0.43 & \rev{0/40/0} & 0.39 & \rev{0/67/0} & 28.00 & 3.76 & \rev{0/0/0} & 1.38 & 0.23 \\
NanoMQ & \texttt{7be56db} & 32.2K & 2.6K & 0/2/2 & 0.69 & 0/10/2 & 1.90 & 2/23/0 & 4.90 & 1.99 & 2/0/0 & 0.28 & 0.06 \\
Neuron & \texttt{6a836b9} & 88.7K & 1.4K & 1/2/2 & 0.03 & 1/28/2 & 0.34 & 2/213/1 & 13.20 & 15.28 & 3/0/0 & 3.40 & 0.74 \\
mynewt-core & \texttt{00be19a} & 751K & 889 & 0/0/2 & 0.14 & 2/21/0 & 0.28 & 1/41/1 & 4.10 & 1.02 & 2/0/0 & 1.33 & 0.18 \\
mynewt-nimble & \texttt{7af6db1} & 236K & 880 & 0/2/1 & 0.03 & 0/6/1 & 0.15 & 0/16/1 & 2.70 & 0.37 & 1/0/0 & 0.36 & 0.05 \\
ConnectedHomeIP & \texttt{236733d} & 1.43M & 8.8K & 0/3/3 & 2.20 & 0/1/3 & 0.10 & 1/34/2 & 77.40 & 2.96 & 2/0/1 & 12.50 & 0.39 \\
TizenRT & \texttt{9265497} & 7.58M & 644 & 0/34/3 & 381.60 & 0/194/3 & 10.50 & 0/98/3 & 240.60 & 79.69 & 3/1/0 & 36.30 & 0.63 \\
TuyaOpen & \texttt{ea97e34} & 4.20M & 1.8K & 0/12/2 & 255.60 & 0/52/2 & 3.80 & 0/158/2 & 21.90 & 5.30 & 2/1/0 & 4.60 & 0.67 \\
iotkit-embedded & \texttt{0d3beee} & 170K & 507 & 0/0/2 & 0.32 & 0/5/2 & 0.19 & 0/33/2 & 5.60 & 0.74 & 2/0/0 & 0.34 & 0.06 \\
\midrule
\textbf{Total} & -- & \textbf{39.72M} & -- & \textbf{\rev{3/91/43}} & \textbf{688.25} & \textbf{\rev{6/587/40}} & \textbf{30.11} & \textbf{\rev{13/1,337/33}} & \textbf{1708.70} & \textbf{158.25} & \textbf{\rev{45/3/1}} & \textbf{90.06} & \textbf{5.03} \\
\bottomrule
\end{tabular}
}
\end{table*}

\noindent\rev{\textbf{Validation.}}
\rev{The reports were validated manually. Two researchers with doctoral training, both experienced in IoT software and in C and C++, independently examined each report against the project source code. A report counts as a TP when it identifies a lifetime violation on a path that the code can take, and as an FP otherwise. The bugs found by \tool were then reported to the project maintainers, whose fixes provide a second, independent confirmation.}

\noindent\textbf{Environment Setup.}
All experiments run on Ubuntu~22.04.5 with Linux~5.15, two AMD EPYC~9654 processors, and 1~TiB of memory.

\subsection{Bug Detection Effectiveness}
\label{subsec:effectiveness}

To evaluate IoT lifetime bug detection effectiveness, we run \tool and three baselines on 20 real-world projects and identify \rev{46} bugs. \rev{Since these projects have no ground truth of lifetime bugs, the 46 bugs are the union of the validated true positives reported by the four tools and serve as the reference set. For each tool we also report how many of them it misses (Missed), which measures its coverage of this set.} \tool finds \rev{45} of them and reports all \rev{45} to the project developers: \rev{40} have been fixed or merged, while \rev{5} remain pending. \rev{One of the fixed bugs, in Zephyr, has been assigned CVE-2026-15892.} Table~\ref{tab:tool-comparison} reports per-project and total TP, FP, \rev{Missed}, and wall-clock time, with model-token usage additionally reported for RepoAudit and \tool; Table~\ref{tab:findings-summary} summarizes the status of the \tool findings.

Cppcheck reports 3 TP \rev{and} 91 FP in 688.25 minutes\rev{, missing 43 of the 46 validated bugs}. Its general-purpose rules miss most bugs involving IoT-specific APIs and ownership wrappers. APHP reports 6 TP \rev{and} 587 FP in 30.11 minutes\rev{, missing 40}. Its focused API post-handling checks are fast, but limited ownership and path context produce many FPs and \rev{missed bugs}. RepoAudit reports 13 TP \rev{and} 1,337 FP \rev{and misses 33}, consuming 1,708.70 minutes and 158.25 million tokens. Its repository-level reasoning recovers more bugs than the other baselines, but broad LLM-assisted exploration incurs substantial noise and cost. \tool reports \rev{45} TP \rev{and} 3 FP in 90.06 minutes using 5.03 million tokens\rev{, missing one}. Its resource specifications, path-sensitive checking, and ownership summaries provide broad coverage, while static pre-screening restricts model calls to candidate verification.

Most of the \rev{46} bugs are missing releases or incomplete cleanup on failed allocation, initialization, connection, I/O, or queue-insertion paths, affecting heap buffers, sockets, file descriptors, packet buffers, TLS sessions, RTOS objects, and driver state. \rev{The remaining bugs are double releases, uses after release, and owned overwrites.} The only bug missed by \tool occurs in ConnectedHomeIP and requires ownership tracking across functions. \tool's core analysis is intraprocedural with summaries for common wrappers and ownership transfers, whereas RepoAudit follows limited caller--callee context and therefore detects this bug.

Overall, \tool \rev{covers 45 of the 46 validated bugs with three FPs}. Compared with RepoAudit, it reduces observed time by 94.7\% and model-token usage by 96.8\%\rev{. Among the compared build-free tools, \tool thus covers more of the validated bugs at lower analysis cost.}

\begin{table}[!t]
\centering
\caption{Status of the \rev{45} bugs reported by \tool.}
\label{tab:findings-summary}
\scriptsize
\setlength{\tabcolsep}{2.5pt}
\renewcommand{\arraystretch}{0.90}
\begin{tabularx}{\columnwidth}{@{}p{0.20\columnwidth}
    >{\raggedright\arraybackslash}X
    >{\raggedright\arraybackslash}p{0.28\columnwidth}@{}}
\toprule
\textbf{Project} & \textbf{Cause} & \textbf{Issue ID (status)} \\
\midrule
\multirow{3}{0.20\columnwidth}{RIOT}
  & Missing lwIP netbuf release & \#22422 (fixed) \\
  & Dangling pthread table entry & \#22445 (reported) \\
  & Missing fuzz-input cleanup & \#22454 (\rev{fixed}) \\
\addlinespace[0pt]
Mosquitto & Unclosed dynsec descriptor & \#3678 (fixed) \\
\addlinespace[0pt]
\multirow{4}{0.20\columnwidth}{paho.mqtt.c}
  & Persistence-read FD leak & \#1681 (\rev{fixed}) \\
  & WebSocket header leak & \#1683 (\rev{fixed}) \\
  & Async-command queue leak & \#1684 (\rev{fixed}) \\
  & \rev{ACK leak on append failure} & \#1685 (\rev{fixed}) \\
\addlinespace[0pt]
\multirow{4}{0.20\columnwidth}{wolfSSL}
  & Azure Sphere SSL double free & \#10800 (fixed) \\
  & MQX client socket leak & \#10840 (fixed) \\
  & IoT/IDE cleanup leaks & \#10847 (fixed) \\
  & Azure Sphere lifecycle bugs & \#10846 (fixed) \\
\addlinespace[0pt]
azure-iot-sdk-c & Callback-content UAF/double-free & \#2734 (\rev{fixed}) \\
\addlinespace[0pt]
\multirow{3}{0.20\columnwidth}{ESP-IDF}
  & Security1 response leak & \rev{\#18804} (fixed) \\
  & HTTPS TLS-session leak & \rev{\#18776} (fixed) \\
  & SDMMC response leak & \#18805 (fixed) \\
\addlinespace[0pt]
\multirow{2}{0.20\columnwidth}{Contiki-NG}
  & Stale Antelope index references & \#3182 (fixed) \\
  & Antelope index-pool leak & \#3192 (fixed) \\
\addlinespace[0pt]
\multirow{2}{0.20\columnwidth}{Zephyr}
  & NAND page-buffer leak & \#112653 (fixed) \\
  & Settings-mgmt heap leaks & \#112782 (fixed\rev{,}\newline \rev{CVE-2026-15892}) \\
\addlinespace[0pt]
\multirow{3}{0.20\columnwidth}{ThreadX}
  & POSIX mq-send buffer leak & \#568 (\rev{fixed}) \\
  & FreeRTOS queue leak & \#570 (\rev{fixed}) \\
  & Module code-buffer leak & \#571 (\rev{fixed}) \\
\addlinespace[0pt]
\multirow{2}{0.20\columnwidth}{\resizebox{0.20\columnwidth}{!}{FreeRTOS-Kernel}}
  & SH2A FPU/TLS buffer leak & \#1443 (fixed) \\
  & POSIX thread-marker leak & \#1447 (fixed) \\
\addlinespace[0pt]
\multirow{3}{0.20\columnwidth}{RT-Thread}
  & lwIP DHCP pbuf leak & \#11590 (\rev{fixed}) \\
  & GICv3 cleanup use-after-free & \#11604 (fixed) \\
  & utimensat link-fn leak & \#11605 (\rev{fixed}) \\
\addlinespace[0pt]
mynewt-nimble & EMSPI ACL mbuf double-free & \#2260 (fixed) \\
\addlinespace[0pt]
\multirow{2}{0.20\columnwidth}{mynewt-core}
  & AT45DB settings leak & \#3701 (fixed) \\
  & Sensor-listener leak & \#3703 (fixed) \\
\addlinespace[0pt]
\addlinespace[0pt]
\multirow{3}{0.20\columnwidth}{TizenRT}
  & FTL internal-buffer leaks & \#7442 (\rev{fixed}) \\
  & rammtd private-data leak & \#7443 (\rev{fixed}) \\
  & Unfreed LWNL event & \#7436 (reported) \\
\addlinespace[0pt]
\multirow{2}{0.20\columnwidth}{NanoMQ}
  & URI-parser realloc leaks & \#2367 (fixed) \\
  & Bridge-dialer cleanup leaks & \#2366 (fixed) \\
\addlinespace[0pt]
\multirow{3}{0.20\columnwidth}{Neuron}
  & Interface-check socket leak & \#2904 (fixed) \\
  & Degrade-timer allocation leak & \#2899 (fixed) \\
  & MQTT protobuf leak & \#2905 (fixed) \\
\addlinespace[0pt]
\multirow{2}{0.20\columnwidth}{\resizebox{0.20\columnwidth}{!}{ConnectedHomeIP}}
  & Android DNS-SD cleanup bugs & \#73018 (fixed) \\
  & WebRTC RTP socket leak & \#73056 (reported) \\
\addlinespace[0pt]
\multirow{2}{0.20\columnwidth}{iotkit-embedded}
  & UART-init FD leak & \#174 (reported) \\
  & \rev{UDP use of a closed FD} & \#175 (reported) \\
\addlinespace[0pt]
\multirow{2}{0.20\columnwidth}{TuyaOpen}
  & UART-init cleanup leak & \#632 (fixed) \\
  & BLE GATT cleanup bug & \#637 (fixed) \\
\midrule
\textbf{Total} & \multicolumn{2}{l@{}}{\textbf{\rev{45} bugs: \rev{40} fixed and \rev{5} reported}} \\
\bottomrule
\end{tabularx}
\end{table}

\subsection{Ablation Study}
\label{subsec:ablation}

To assess the contribution of each component to \tool, we disable one component at a time while keeping the rest of the pipeline unchanged. We evaluate IoT-specific resource contracts by retaining only the POSIX contracts, and separately disable acquire/release summaries, ownership-sink summaries, failure-aware path refinement, and LLM verification. Table~\ref{tab:ablation} reports the static candidates, reports retained after verification, and final TP/FP/\rev{Missed} for each configuration.

\begin{table}[!t]
\centering
\caption{Ablation of \tool on 20 projects. Static candidates precede LLM verification; reports are the retained candidates and equal TP plus FP. \rev{Missed} is counted against the 46 validated bugs. Time is in minutes and tokens are in millions.}
\label{tab:ablation}
\fontsize{6.6}{7.8}\selectfont
\setlength{\tabcolsep}{1.1pt}
\renewcommand{\arraystretch}{1.05}
\begin{tabularx}{\columnwidth}{@{}Xcccrr@{}}
\toprule
Configuration & Static Cand. & Reports & TP/FP/\rev{Missed} & Time & Tokens \\
\midrule
Full \tool                    & \rev{241}    & \rev{48}  & \rev{45/3/1}              & 90.06 & 5.03M \\
POSIX-only contracts          & 69           & 28  & \rev{27/1/19}             & 72.32 & 2.94M \\
No acquire/release summaries  & 51           & 17  & \rev{16/1/30}             & 40.90 & 2.43M \\
No ownership-sink summaries   & \rev{414}    & \rev{50}  & \rev{45/5/1}             & 122.50 & 7.51M \\
No path refinement            & \rev{540}    & \rev{49}  & \rev{45/4/1}              & 133.60 & 7.46M \\
No LLM verifier               & \rev{241}    & \rev{241} & \rev{45/196/1}            & 34.80 & 0M \\
\bottomrule
\end{tabularx}
\end{table}

\subsubsection{Components That Determine Detection}

Contracts and acquire/release summaries determine which resources are tracked. POSIX-only contracts reduce static candidates from \rev{241} to 69 and lose \rev{18} non-POSIX bugs; together with the cross-function bug missed by the full configuration, this yields \rev{19 missed bugs}. Removing acquire/release summaries reduces static candidates to 51 and TPs to 16 because acquisitions hidden behind project helpers are no longer tracked. Their low FP counts reflect smaller candidate sets, not better precision.

\subsubsection{Components That Control Candidate Quality}

Ownership sinks and path refinement decide whether an outstanding obligation is a leak, a valid transfer, or a failed acquisition. Neither affects which resources are tracked, both configurations locate all \rev{45} bugs, but each enlarges the candidate set the verifier must process. Removing path refinement raises static candidates to \rev{540} and leaves four FPs (133.60 minutes, 7.46M tokens); removing ownership sinks raises them to \rev{414} and leaves five FPs (122.50 minutes, 7.51M tokens). Unmodelled transfers are the harder residue, since resolving them requires context outside the analyzed function. Both components preserve coverage while reducing verification cost.

\subsubsection{LLM Verification}

The full and verifier-free configurations produce the same \rev{241} static candidates containing the same \rev{45} bugs. The verifier removes 193 of 196 FPs and no TP, reducing the final reports by \rev{80.1}\% at a cost of 55.26 minutes and 5.03M tokens. The other ablations show that this cost grows with static noise.

In summary, contracts and acquire/release summaries determine coverage, ownership sinks and path refinement control static noise, and LLM verification removes the remaining FPs. Each component contributes to the final balance of coverage and cost in \tool.

\subsection{Runtime Impact Case Studies}
\label{subsec:impact}

\rev{To examine what a detected bug does once its failure path is taken,} we reproduce \rev{five} representative network-facing bugs and compare their buggy and fixed variants. Each affected function is extracted with its surrounding cleanup and failure-handling code into a standalone harness that preserves the original control flow. Since every triggered failure loses \rev{a fixed amount of resource}, accumulation is deterministic and the reported curves are exact. In Fig.~\ref{fig:impact-trend}, red denotes the buggy revision, green denotes the fixed revision, the shaded region begins when the resource is exhausted, and a dashed red line indicates that the buggy process cannot recover after exhaustion.

\subsubsection{\rev{Zephyr Settings-Read Buffer Leak (Issue \#112782, CVE-2026-15892)}}

\begin{revised}
Figure~\ref{fig:impact-trend}(a) plots denied settings-read requests against leaked kernel-heap bytes. The MCUmgr settings handler allocates a name buffer and a value buffer and then asks the application's access hook whether the read is allowed; on denial, the buggy handler returns without freeing them. No fault is injected: any management client that reads a protected setting takes this path. With Zephyr's default 32-byte limits and the 2,048-byte kernel heap of its MCUmgr test configuration, a denied request leaks up to 64 bytes and 32 such requests exhaust the heap, after which reads that the hook allows fail as well. The fixed handler frees both buffers, keeping the green line at zero through 512 requests.
\end{revised}

\subsubsection{Neuron Interface-Check Socket Leak (Issue \#2904)}

Figure~\ref{fig:impact-trend}(\rev{b}) plots repeated interface-check failures against live descriptors. Each failed query returns without closing its newly created socket, so the red line rises by one descriptor per trigger. The harness runs under a 128-descriptor limit and the process already holds six descriptors, so the leak accumulates to 122 before the limit is reached and the next check fails with \texttt{EMFILE} at trigger 123; the dashed plateau means later checks cannot acquire a socket and monitoring cannot recover. The harness substitutes UDP for unavailable raw \texttt{PF\_PACKET} sockets while preserving the same lifetime path. The fixed revision closes the socket, keeping the green line at zero through 512 failures.

\subsubsection{paho.mqtt.c Persistence-Read FD Leak (Issue \#1681)}

Figure~\ref{fig:impact-trend}(\rev{c}) plots failed persistence reads against live descriptors. After \texttt{fopen()} succeeds, a buffer-allocation failure returns without \texttt{fclose()}, leaking one descriptor per read. Under the same descriptor limit and baseline occupancy as above, the red line reaches 122 retained descriptors and the next read fails with \texttt{EMFILE} at trigger 123, after which persistence, file, and socket operations may fail. The fixed revision closes the file before returning, so the green line remains at zero through 512 repetitions.

\subsubsection{ESP-IDF HTTPS TLS-Session Leak (Issue \rev{\#18776})}

Figure~\ref{fig:impact-trend}(\rev{d}) plots injected transport-context allocation failures against live TLS sessions. The failure occurs after TLS creation and handshake but before ownership transfer to HTTPD, and the buggy path omits session deletion. One session survives each trigger until all 64 slots are occupied at trigger 64; the dashed plateau means no later HTTPS session can be established. The fixed path deletes the partially initialized session, keeping the green line at zero through 512 triggers.

\subsubsection{ConnectedHomeIP RTP Socket Leak (Issue \#73056)}

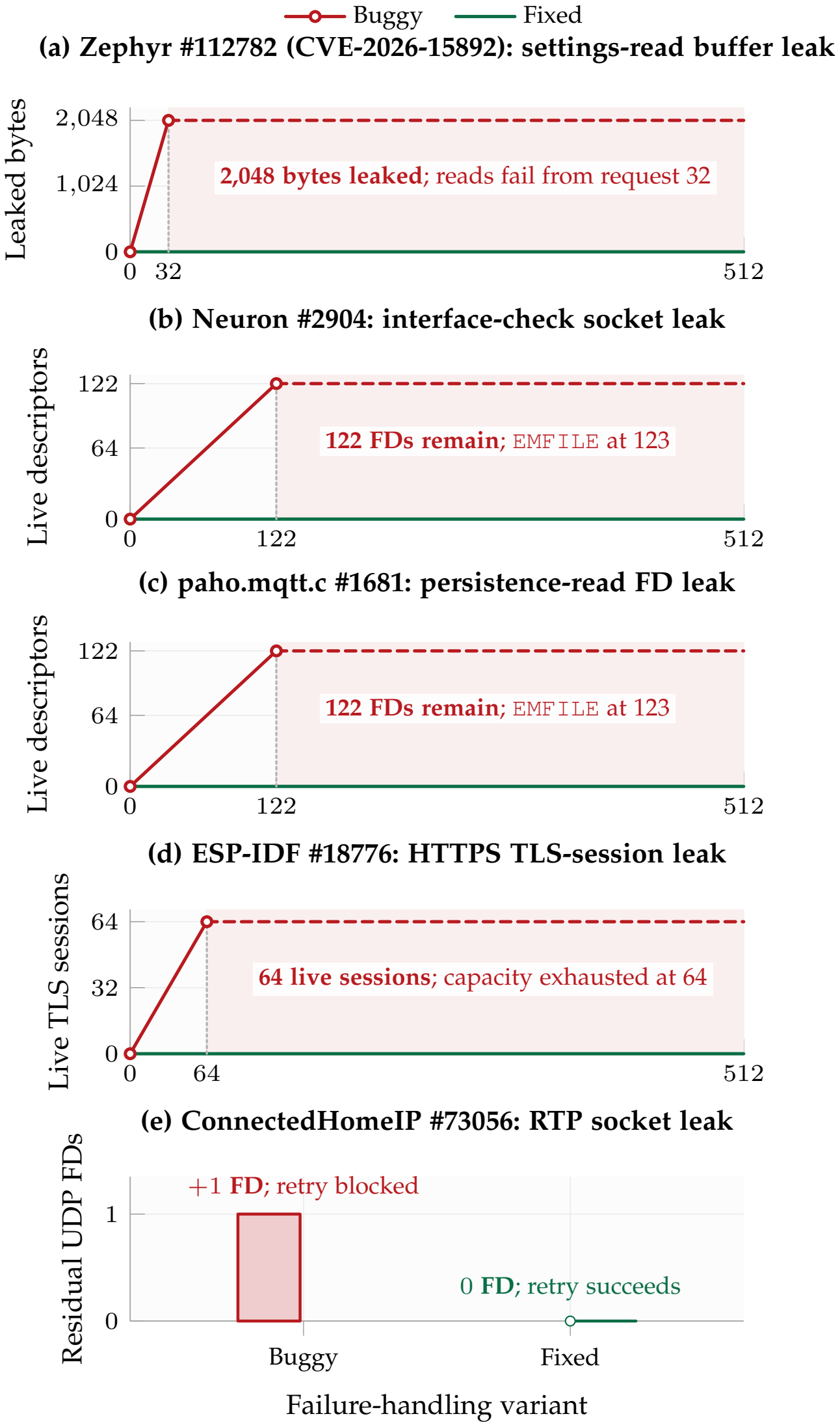
\begin{figure}[t]
\centering
\vspace{-0.3em}
\begin{tikzpicture}
\begin{groupplot}[
group style={group size=1 by 5,vertical sep=1.25cm},
width=0.88\columnwidth,
height=3.05cm,
tick label style={font=\scriptsize},
label style={font=\footnotesize},
title style={font=\footnotesize\bfseries,align=center,at={(axis description cs:0.5,1.08)},anchor=south},
axis x line*=bottom,
axis y line*=left,
axis line style={gray!70,line width=0.35pt},
axis background/.style={fill=black!1},
grid=major,
major grid style={draw=gray!18,line width=0.25pt},
every axis plot/.append style={line cap=round,line join=round},
clip=false
]
\nextgroupplot[xmin=0,xmax=512,ymin=0,ymax=2250,xtick={0,32,512},ytick={0,1024,2048},title={\rev{(a) Zephyr \#112782 (CVE-2026-15892): settings-read buffer leak}},ylabel={Leaked bytes}]
\path[fill=nlLeak!7,draw=none] (axis cs:32,0) rectangle (axis cs:512,2250);
\addplot[nlLeak,line width=0.95pt,mark=*,mark options={fill=white,solid},mark size=1.4pt] coordinates {(0,0) (32,2048)};
\addplot[nlLeak,line width=0.95pt,densely dashed] coordinates {(32,2048) (512,2048)};
\addplot[nlFix,line width=0.95pt] coordinates {(0,0) (512,0)};
\addplot[gray!58,densely dotted,line width=0.65pt,forget plot] coordinates {(32,0) (32,2048)};
\node[anchor=west,align=left,fill=white,fill opacity=0.88,text opacity=1,inner xsep=1.6pt,inner ysep=1.2pt,font=\scriptsize,text=nlLeak] at (axis cs:70,1150) {\textbf{2,048 bytes leaked}; reads fail from request 32};
\nextgroupplot[xmin=0,xmax=512,ymin=0,ymax=130,xtick={0,122,512},ytick={0,64,122},title={(\rev{b}) Neuron \#2904: interface-check socket leak},ylabel={Live descriptors},legend to name=impactLegend,legend columns=2,legend style={draw=none,fill=none,font=\scriptsize,/tikz/every even column/.append style={column sep=7pt}}]
\path[fill=nlLeak!7,draw=none] (axis cs:122,0) rectangle (axis cs:512,130);
\addplot[nlLeak,line width=0.95pt,mark=*,mark options={fill=white,solid},mark size=1.4pt] coordinates {(0,0) (122,122)};
\addlegendentry{Buggy}
\addplot[nlLeak,line width=0.95pt,densely dashed,forget plot] coordinates {(122,122) (512,122)};
\addplot[nlFix,line width=0.95pt] coordinates {(0,0) (512,0)};
\addlegendentry{Fixed}
\addplot[gray!58,densely dotted,line width=0.65pt,forget plot] coordinates {(122,0) (122,122)};
\node[anchor=west,align=left,fill=white,fill opacity=0.88,text opacity=1,inner xsep=1.6pt,inner ysep=1.2pt,font=\scriptsize,text=nlLeak] at (axis cs:158,70) {\textbf{122 FDs remain}; \texttt{EMFILE} at 123};
\nextgroupplot[xmin=0,xmax=512,ymin=0,ymax=130,xtick={0,122,512},ytick={0,64,122},title={(\rev{c}) paho.mqtt.c \#1681: persistence-read FD leak},ylabel={Live descriptors}]
\path[fill=nlLeak!7,draw=none] (axis cs:122,0) rectangle (axis cs:512,130);
\addplot[nlLeak,line width=0.95pt,mark=*,mark options={fill=white,solid},mark size=1.4pt] coordinates {(0,0) (122,122)};
\addplot[nlLeak,line width=0.95pt,densely dashed] coordinates {(122,122) (512,122)};
\addplot[nlFix,line width=0.95pt] coordinates {(0,0) (512,0)};
\addplot[gray!58,densely dotted,line width=0.65pt,forget plot] coordinates {(122,0) (122,122)};
\node[anchor=west,align=left,fill=white,fill opacity=0.88,text opacity=1,inner xsep=1.6pt,inner ysep=1.2pt,font=\scriptsize,text=nlLeak] at (axis cs:158,70) {\textbf{122 FDs remain}; \texttt{EMFILE} at 123};
\nextgroupplot[xmin=0,xmax=512,ymin=0,ymax=70,xtick={0,64,512},ytick={0,32,64},title={(\rev{d}) ESP-IDF \rev{\#18776}: HTTPS TLS-session leak},ylabel={Live TLS sessions}]
\path[fill=nlLeak!7,draw=none] (axis cs:64,0) rectangle (axis cs:512,70);
\addplot[nlLeak,line width=0.95pt,mark=*,mark options={fill=white,solid},mark size=1.4pt] coordinates {(0,0) (64,64)};
\addplot[nlLeak,line width=0.95pt,densely dashed] coordinates {(64,64) (512,64)};
\addplot[nlFix,line width=0.95pt] coordinates {(0,0) (512,0)};
\addplot[gray!58,densely dotted,line width=0.65pt,forget plot] coordinates {(64,0) (64,64)};
\node[anchor=west,align=left,fill=white,fill opacity=0.88,text opacity=1,inner xsep=1.6pt,inner ysep=1.2pt,font=\scriptsize,text=nlLeak] at (axis cs:102,36) {\textbf{64 live sessions}; capacity exhausted at 64};
\nextgroupplot[ybar,bar width=18pt,ymin=0,ymax=1.35,symbolic x coords={Buggy,Fixed},xtick={Buggy,Fixed},ytick={0,1},title={(\rev{e}) ConnectedHomeIP \#73056: RTP socket leak},xlabel={Failure-handling variant},ylabel={Residual UDP FDs},enlarge x limits=0.65]
\addplot[fill=nlLeak!22,draw=nlLeak,line width=0.85pt] coordinates {(Buggy,1)};
\addplot[fill=nlFix!22,draw=nlFix,line width=0.85pt] coordinates {(Fixed,0)};
\addplot[nlFix,only marks,mark=*,mark options={fill=white},mark size=1.4pt,forget plot] coordinates {(Fixed,0)};
\node[anchor=south,align=center,font=\scriptsize,text=nlLeak] at (axis cs:Buggy,1.02) {\textbf{$+1$ FD}; retry blocked};
\node[anchor=south,align=center,font=\scriptsize,text=nlFix] at (axis cs:Fixed,0.08) {\textbf{$0$ FD}; retry succeeds};
\end{groupplot}
\node[anchor=south] at ($(group c1r1.north)+(0,0.55cm)$) {\pgfplotslegendfromname{impactLegend}};
\end{tikzpicture}
\vspace{-0.4em}
\caption{Runtime impact of \rev{five} representative bugs under injected failures\rev{; in (a) the failures are denied requests}. Red denotes the buggy variant, green the fixed variant, shaded regions executions after exhaustion, and dashed lines the resulting unrecoverable plateau.}
\label{fig:impact-trend}
\vspace{-0.4em}
\end{figure}

Figure~\ref{fig:impact-trend}(\rev{e}) compares residual UDP descriptors after one partial-initialization failure. The first RTP socket succeeds and the second fails; the buggy path retains the first socket, shown by the red \(+1\) bar, and leaves state that rejects a later attempt. Thus one failure blocks recovery without gradual exhaustion. The fixed path closes the socket and resets the state, producing zero residual descriptors and a successful retry.

Together, these cases show that lifetime bugs either exhaust bounded resources under repeated failures or leave stale ownership that blocks recovery after a single failure. The fixed variants eliminate both effects\rev{, so the loss is attributable to the missing cleanup alone}.

\section{\rev{Discussion}}
\label{sec:discussion}

\begin{revised}
\noindent\textbf{Scope of the analysis.}
\tool tracks a resource within one function and relies on summaries for the functions it calls. This matches the pattern behind most of the bugs we found, in which a handle is acquired and then lost on an error path of the same function. Prior work also reports that about three quarters of C/C++ vulnerabilities are intraprocedural~\cite{li2024interprocedural}. The analysis leaves out lifetimes that span several functions without passing through a summarized helper, and the bug that \tool missed in ConnectedHomeIP is of this kind. We leave interprocedural obligation tracking to future work. Resources managed by reference counts, ownership handed to callbacks, handles stored in nested containers, and transfers between concurrent tasks are also outside the model. For such code \tool may miss a bug, or it may report a candidate that the verifier must judge from the function body alone.

\noindent\textbf{Applying \tool to a new platform.}
A platform whose allocator follows the C library naming convention needs no configuration. Any other resource interface needs a contract of a few lines that names the acquire and release APIs, the location of the handle, and the success condition; Table~\ref{tab:contracts} shows the size of the contracts used in our evaluation. Helpers defined by a project need no specification. Summary inference, however, follows only direct calls, casts, simple aliases, and common stores, so a helper that reaches a platform API through a function pointer is not summarized.

\noindent\textbf{Interpreting the evaluation.}
The evaluated projects have no ground truth of lifetime bugs. Our results therefore show which bugs each tool finds and how many reports must be examined to find them, and they do not show how many bugs remain. The TP and FP labels come from manual inspection by two researchers, and for the bugs that \tool found they are corroborated by the maintainers, who have fixed 40 of the 45. The runtime case studies show the consequence of a bug once its failure path is executed; how often a deployed device executes that path depends on its environment and workload.
\end{revised}

\section{Related Work}
\label{sec:related}

\begin{revised}
\noindent\textbf{Static lifetime-bug detection.}
Static checkers for missing releases and illegal API sequences date back to compiler extensions and rule inference~\cite{engler2001bugs,chou2001oserrors}. For C and C++ leaks, later analyses add flow-, context-, and path-sensitivity~\cite{heine2003leak,xie2005leak}, value-flow reasoning~\cite{cherem2007leak,saber}, and partial call-path analysis~\cite{pca}, and industrial tools package comparable checkers~\cite{bessey2010billion,clangsa,infer,codeql,cppcheck}. These analyses are interprocedural and more precise about aliasing than \tool, but most require a build and model a fixed set of allocators. CoBOT also targets C/C++ code that cannot be compiled, and it handles functions whose code is unavailable through summaries or by retrieving the library source~\cite{cobot}. Two leak detectors for C are closer to ours. Hector detects release omissions in error-handling code by contrasting the releases on different error paths of one function~\cite{hector}; it therefore needs a reference path that performs the release, whereas \tool derives the obligation from a contract. K-MELD pairs specialized allocators with their deallocators and applies ownership reasoning to locate missing releases~\cite{kmeld}; it targets heap memory in the Linux kernel and analyzes compiled LLVM IR. \tool tracks non-memory resources whose handle location and success convention vary by API, and it analyzes unbuilt source.

\noindent\textbf{Typestate and ownership specifications.}
Resource obligations are an instance of typestate~\cite{strom1986typestate}, which has also been used to detect use-after-free bugs statically~\cite{yan2017typestate} and to guide fuzzing toward them~\cite{uafl}, and Relda studies resource leaks on Android~\cite{relda}. Closest to our obligation model is the Resource Leak Checker~\cite{kellogg2021rlc}, a sound, type-based verifier of must-call obligations that relies on ownership annotations, which later work infers~\cite{shadab2023inference}. Both target Java or C\#, where the resource is the returned object and failure is an exception, and they are not applicable to the C and C++ code studied here. In C and C++ the handle may be an output argument and success is encoded in a return value, so \tool's contracts carry a handle location and a success predicate, and its summaries are inferred from unbuilt source without annotations. Specifications can also be extracted from API documentation~\cite{ren2020apimisuse}, mined from code corpora or patches~\cite{rok,aphp}, or generated automatically for library APIs~\cite{spectre,specguru}. IoT SDK helpers often have few call sites and no patch history, so \tool infers their effects from their code.

\noindent\textbf{Dynamic analysis and firmware testing.}
Valgrind and AddressSanitizer report leaks and invalid uses with direct evidence~\cite{valgrind,addresssanitizer}, and MemLock guides fuzzing by memory consumption to expose leaks~\cite{memlock}, but such instrumentation is often unavailable on embedded targets. Embedded security research instead analyzes firmware images~\cite{costin2014firmware} or re-hosts and fuzzes firmware~\cite{firmadyne,p2im,halucinator,fuzzware}. To expose a lifetime bug, these techniques must drive execution into a failure branch and repeat it until a bounded pool is depleted. \tool is complementary: it reports the leaking path statically, and fault injection can then confirm it (Section~\ref{subsec:impact}).

\noindent\textbf{LLM-assisted analysis.}
Several systems combine a language model with static analysis. InferROI uses a model to infer which calls acquire and release resources and is implemented for Java~\cite{inferroi}. MemHint generates summaries of project-specific memory-management functions with a model, validates them, and injects them into CodeQL and Infer~\cite{memhint}; it targets heap memory and inherits the input requirements of those analyzers. LLift uses a model to resolve cases that a static analyzer leaves undecided for use-before-initialization bugs in the Linux kernel~\cite{llift}, and RepoAudit lets an agent explore a repository on demand to audit data-flow bugs~\cite{repoaudit}. CognixShield gives a model retrieved program context to detect vulnerable API usage in large Java codebases~\cite{cognixshield}. Learned classifiers have also been used to triage the warnings of static analyzers and of vulnerability-detection models~\cite{deepfwi,untrustvul}. \tool differs in where the model is used. Summaries are inferred by static analysis and cover several resource kinds, and the model only reviews one function body per candidate set and can only discard candidates. This bounds model cost by the number of candidates and keeps each report traceable to a statically derived obligation violation. In return, \tool cannot report a bug that the static stage misses, and the verifier has no context beyond the function body.
\end{revised}

\section{Conclusion}
\label{sec:conclusion}

Resource lifetime bugs in IoT software can accumulate into reliability failures along failure and recovery paths. \tool detects them by combining reusable resource contracts, project-level acquire, release, and ownership-sink summaries, failure-aware obligation analysis, and LLM-based candidate verification.
Across 20 production projects, \tool detects and reports \rev{45} previously unknown bugs, \rev{40} of which have been fixed or merged\rev{, and one of which has been assigned a CVE identifier (CVE-2026-15892)}. Ablation results show that contracts and acquire/release summaries provide coverage, while ownership-sink summaries, path refinement, and LLM verification improve precision and efficiency. \rev{Runtime case studies on five representative bugs show that repeated failures exhaust descriptors, TLS sessions, or the kernel heap and that a single failure can block recovery}.

% Acknowledgments. IEEE Computer Society journals use the plural heading.
% Omitted in anonymous mode (\anonymoustrue in main.tex), since funding and
% thanks can identify the authors.
\ifanonymous\else
\section*{Acknowledgments}
This work was supported by the National Natural Science Foundation of China (Nos.~62402241, 62372248, and 62272244), the Natural Science Foundation of the Jiangsu Higher Education Institutions of China (No.~24KJD520006), the Natural Science Research Start-up Foundation of Recruiting Talents of Nanjing University of Posts and Telecommunications (No.~NY223189), the Natural Science Foundation of Jiangsu Province (No.~BK20200753), the Key Program of the Natural Science Foundation of Jiangsu (No.~24KJA520006), and the Natural Science Foundation for Excellent Young Scholars of Jiangsu Province (No.~BK20250143).
\fi

% References via BibTeX. Entries live in reference.bib; IEEEtran.bst gives the
% IEEE style. Build order: pdflatex -> bibtex -> pdflatex -> pdflatex.
\bibliographystyle{IEEEtran}
\bibliography{reference}

@inproceedings{engler2001bugs,
  title     = {Bugs as Deviant Behavior: A General Approach to Inferring Errors in Systems Code},
  author    = {Engler, Dawson and Chen, David Yu and Hallem, Seth and Chou, Andy and Chelf, Benjamin},
  booktitle = {Proceedings of the Eighteenth ACM Symposium on Operating Systems Principles},
  pages     = {57--72},
  year      = {2001},
  publisher = {Association for Computing Machinery},
  doi       = {10.1145/502059.502041}
}

@inproceedings{chou2001oserrors,
  title     = {An Empirical Study of Operating Systems Errors},
  author    = {Chou, Andy and Yang, Junfeng and Chelf, Benjamin and Hallem, Seth and Engler, Dawson},
  booktitle = {Proceedings of the Eighteenth ACM Symposium on Operating Systems Principles},
  pages     = {73--88},
  year      = {2001},
  publisher = {Association for Computing Machinery},
  doi       = {10.1145/502059.502042}
}

@article{bessey2010billion,
  title     = {A Few Billion Lines of Code Later: Using Static Analysis to Find Bugs in the Real World},
  author    = {Bessey, Al and Block, Ken and Chelf, Benjamin and Chou, Andy and Fulton, Bryan and Hallem, Seth and Henri-Gros, Charles and Kamsky, Asya and McPeak, Scott and Engler, Dawson},
  journal   = {Communications of the ACM},
  volume    = {53},
  number    = {2},
  pages     = {66--75},
  year      = {2010},
  month     = feb,
  publisher = {Association for Computing Machinery},
  doi       = {10.1145/1646353.1646374}
}

@inproceedings{heine2003leak,
  title     = {A Practical Flow-Sensitive and Context-Sensitive {C} and {C++} Memory Leak Detector},
  author    = {Heine, David L. and Lam, Monica S.},
  booktitle = {Proceedings of the ACM SIGPLAN 2003 Conference on Programming Language Design and Implementation},
  pages     = {168--181},
  year      = {2003},
  publisher = {Association for Computing Machinery},
  doi       = {10.1145/781131.781150}
}

@inproceedings{xie2005leak,
  title     = {Context- and Path-Sensitive Memory Leak Detection},
  author    = {Xie, Yichen and Aiken, Alex},
  booktitle = {Proceedings of the 10th European Software Engineering Conference Held Jointly with the 13th ACM SIGSOFT International Symposium on Foundations of Software Engineering},
  pages     = {115--125},
  year      = {2005},
  publisher = {Association for Computing Machinery},
  doi       = {10.1145/1081706.1081728}
}

@inproceedings{cherem2007leak,
  title     = {Practical Memory Leak Detection Using Guarded Value-Flow Analysis},
  author    = {Cherem, Sigmund and Princehouse, Lonnie and Rugina, Radu},
  booktitle = {Proceedings of the ACM SIGPLAN 2007 Conference on Programming Language Design and Implementation},
  pages     = {480--491},
  year      = {2007},
  publisher = {Association for Computing Machinery},
  doi       = {10.1145/1250734.1250789}
}

@inproceedings{saber,
  title     = {Static Memory Leak Detection Using Full-Sparse Value-Flow Analysis},
  author    = {Sui, Yulei and Ye, Ding and Xue, Jingling},
  booktitle = {Proceedings of the 2012 International Symposium on Software Testing and Analysis},
  pages     = {254--264},
  year      = {2012},
  publisher = {Association for Computing Machinery},
  doi       = {10.1145/2338965.2336784}
}

@inproceedings{pca,
  title     = {{PCA}: Memory Leak Detection Using Partial Call-Path Analysis},
  author    = {Li, Wen and Cai, Haipeng and Sui, Yulei and Manz, David},
  booktitle = {Proceedings of the 28th ACM Joint Meeting on European Software Engineering Conference and Symposium on the Foundations of Software Engineering},
  pages     = {1621--1625},
  year      = {2020},
  publisher = {Association for Computing Machinery},
  doi       = {10.1145/3368089.3417923}
}

@inproceedings{relda,
  title     = {Characterizing and Detecting Resource Leaks in {Android} Applications},
  author    = {Guo, Chaorong and Zhang, Jian and Yan, Jun and Zhang, Zhiqiang and Zhang, Yanli},
  booktitle = {2013 28th IEEE/ACM International Conference on Automated Software Engineering},
  pages     = {389--398},
  year      = {2013},
  publisher = {IEEE},
  doi       = {10.1109/ASE.2013.6693097}
}

@inproceedings{rok,
  title     = {Mining Resource-Operation Knowledge to Support Resource Leak Detection},
  author    = {Wang, Chong and Lou, Yiling and Peng, Xin and Liu, Jianan and Zou, Baihan},
  booktitle = {Proceedings of the 31st ACM Joint European Software Engineering Conference and Symposium on the Foundations of Software Engineering},
  pages     = {986--998},
  year      = {2023},
  publisher = {Association for Computing Machinery},
  doi       = {10.1145/3611643.3616315}
}

@inproceedings{infer,
  title     = {Moving Fast with Software Verification},
  author    = {Calcagno, Cristiano and Distefano, Dino and Dubreil, Jeremy and Gabi, Dominik and Hooimeijer, Pieter and Luca, Martino and O'Hearn, Peter and Papakonstantinou, Irene and Purbrick, Jim and Rodriguez, Dulma},
  booktitle = {NASA Formal Methods},
  series    = {Lecture Notes in Computer Science},
  volume    = {9058},
  pages     = {3--11},
  year      = {2015},
  publisher = {Springer International Publishing},
  doi       = {10.1007/978-3-319-17524-9_1}
}

@inproceedings{aphp,
  title     = {Detecting {API} {Post-Handling} Bugs Using Code and Description in Patches},
  author    = {Lin, Miaoqian and Chen, Kai and Xiao, Yang},
  booktitle = {32nd USENIX Security Symposium (USENIX Security 23)},
  pages     = {3709--3726},
  year      = {2023},
  month     = aug,
  publisher = {USENIX Association},
  isbn      = {978-1-939133-37-3},
  xurl       = {https://www.usenix.org/conference/usenixsecurity23/presentation/lin}
}

@inproceedings{inferroi,
  title     = {Boosting Static Resource Leak Detection via {LLM}-Based Resource-Oriented Intention Inference},
  author    = {Wang, Chong and Liu, Jianan and Peng, Xin and Liu, Yang and Lou, Yiling},
  booktitle = {Proceedings of the 47th IEEE/ACM International Conference on Software Engineering},
  pages     = {2905--2917},
  year      = {2025},
  publisher = {IEEE},
  doi       = {10.1109/ICSE55347.2025.00131}
}

@misc{memhint,
  title         = {Finding Memory Leaks in {C/C++} Programs via Neuro-Symbolic Augmented Static Analysis},
  author        = {Huang, Huihui and Shi, Jieke and Wang, Bo and Yang, Zhou and Lo, David},
  year          = {2026},
  eprint        = {2603.27224},
  archiveprefix = {arXiv},
  primaryclass  = {cs.SE},
  doi           = {10.48550/arXiv.2603.27224},
  howpublished          = {arXiv preprint arXiv:2603.27224}
}

@inproceedings{repoaudit,
  title     = {{RepoAudit}: An Autonomous {LLM}-Agent for Repository-Level Code Auditing},
  author    = {Guo, Jinyao and Wang, Chengpeng and Xu, Xiangzhe and Su, Zian and Zhang, Xiangyu},
  booktitle = {Proceedings of the 42nd International Conference on Machine Learning},
  series    = {Proceedings of Machine Learning Research},
  volume    = {267},
  pages     = {21083--21100},
  year      = {2025},
  publisher = {PMLR},
  xurl       = {https://proceedings.mlr.press/v267/guo25n.html}
}

@inproceedings{costin2014firmware,
  title     = {A Large-Scale Analysis of the Security of Embedded Firmwares},
  author    = {Costin, Andrei and Zaddach, Jonas and Francillon, Aur{\'e}lien and Balzarotti, Davide},
  booktitle = {23rd USENIX Security Symposium (USENIX Security 14)},
  pages     = {95--110},
  year      = {2014},
  publisher = {USENIX Association},
  isbn      = {978-1-931971-15-7},
  xurl       = {https://www.usenix.org/conference/usenixsecurity14/technical-sessions/presentation/costin}
}

@inproceedings{firmadyne,
  title     = {Towards Automated Dynamic Analysis for {Linux}-Based Embedded Firmware},
  author    = {Chen, Daming D. and Egele, Manuel and Woo, Maverick and Brumley, David},
  booktitle = {Proceedings of the Network and Distributed System Security Symposium},
  year      = {2016},
  publisher = {Internet Society},
  doi       = {10.14722/ndss.2016.23415},
  xurl       = {https://www.ndss-symposium.org/ndss2016/towards-automated-dynamic-analysis-linux-based-embedded-firmware/}
}

@inproceedings{p2im,
  title     = {{P2IM}: Scalable and Hardware-Independent Firmware Testing via Automatic Peripheral Interface Modeling},
  author    = {Feng, Bo and Mera, Alejandro and Lu, Long},
  booktitle = {29th USENIX Security Symposium (USENIX Security 20)},
  pages     = {1237--1254},
  year      = {2020},
  publisher = {USENIX Association},
  isbn      = {978-1-939133-17-5},
  xurl       = {https://www.usenix.org/conference/usenixsecurity20/presentation/feng}
}

@inproceedings{halucinator,
  title     = {{HALucinator}: Firmware Re-hosting Through Abstraction Layer Emulation},
  author    = {Clements, Abraham A. and Gustafson, Eric and Scharnowski, Tobias and Grosen, Paul and Fritz, David and Kruegel, Christopher and Vigna, Giovanni and Bagchi, Saurabh and Payer, Mathias},
  booktitle = {29th USENIX Security Symposium (USENIX Security 20)},
  pages     = {1201--1218},
  year      = {2020},
  publisher = {USENIX Association},
  isbn      = {978-1-939133-17-5},
  xurl       = {https://www.usenix.org/conference/usenixsecurity20/presentation/clements}
}

@inproceedings{fuzzware,
  title     = {{Fuzzware}: Using Precise {MMIO} Modeling for Effective Firmware Fuzzing},
  author    = {Scharnowski, Tobias and Bars, Nils and Schloegel, Moritz and Gustafson, Eric and Muench, Marius and Vigna, Giovanni and Kruegel, Christopher and Holz, Thorsten and Abbasi, Ali},
  booktitle = {31st USENIX Security Symposium (USENIX Security 22)},
  pages     = {1239--1256},
  year      = {2022},
  publisher = {USENIX Association},
  isbn      = {978-1-939133-31-1},
  xurl       = {https://www.usenix.org/conference/usenixsecurity22/presentation/scharnowski}
}

@misc{clangsa,
  author       = {{LLVM Project}},
  title        = {{Clang Static Analyzer}},
  year         = {2026},
  howpublished = {\url{https://clang.llvm.org/docs/ClangStaticAnalyzer.html}},
  note         = {Accessed: Jul. 19, 2026}
}

@misc{codeql,
  author       = {{GitHub}},
  title        = {{CodeQL} Documentation},
  year         = {2026},
  howpublished = {\url{https://codeql.github.com/docs/}},
  note         = {Accessed: Jul. 19, 2026}
}

@misc{cppcheck,
  author       = {{Cppcheck Project}},
  title        = {{Cppcheck}: A Tool for Static {C/C++} Code Analysis},
  year         = {2026},
  howpublished = {\url{https://cppcheck.sourceforge.io/}},
  note         = {Accessed: Jul. 19, 2026}
}

@misc{espidf18776,
  author       = {{Espressif Systems}},
  title        = {{esp\_https\_server}: {TLS} Session Leak When {transport\_ctx} Allocation Fails in {httpd\_ssl\_open()}},
  year         = {2026},
  howpublished = {GitHub issue \#18776, \url{https://github.com/espressif/esp-idf/issues/18776}},
  note         = {Accessed: Jul. 31, 2026}
}

@article{strom1986typestate,
  title   = {Typestate: A Programming Language Concept for Enhancing Software Reliability},
  author  = {Strom, Robert E. and Yemini, Shaula},
  journal = {IEEE Transactions on Software Engineering},
  volume  = {SE-12},
  number  = {1},
  pages   = {157--171},
  year    = {1986},
  month   = jan,
  doi     = {10.1109/TSE.1986.6312929}
}

@inproceedings{valgrind,
  author    = {Nethercote, Nicholas and Seward, Julian},
  title     = {{Valgrind}: A Framework for Heavyweight Dynamic Binary Instrumentation},
  booktitle = {Proceedings of the 28th ACM SIGPLAN Conference on Programming Language Design and Implementation},
  pages     = {89--100},
  year      = {2007},
  publisher = {Association for Computing Machinery},
  doi       = {10.1145/1250734.1250746}
}

@inproceedings{addresssanitizer,
  author    = {Serebryany, Konstantin and Bruening, Derek and Potapenko, Alexander and Vyukov, Dmitry},
  title     = {{AddressSanitizer}: A Fast Address Sanity Checker},
  booktitle = {2012 USENIX Annual Technical Conference (USENIX ATC 12)},
  pages     = {309--318},
  year      = {2012},
  publisher = {USENIX Association}
}

@inproceedings{hector,
  title     = {Hector: Detecting Resource-Release Omission Faults in Error-Handling Code for Systems Software},
  author    = {Saha, Suman and Lozi, Jean-Pierre and Thomas, Ga{\"e}l and Lawall, Julia L. and Muller, Gilles},
  booktitle = {Proceedings of the 43rd Annual IEEE/IFIP International Conference on Dependable Systems and Networks},
  pages     = {1--12},
  year      = {2013},
  publisher = {IEEE}
}

@inproceedings{kmeld,
  title     = {Detecting Kernel Memory Leaks in Specialized Modules with Ownership Reasoning},
  author    = {Emamdoost, Navid and Wu, Qiushi and Lu, Kangjie and McCamant, Stephen},
  booktitle = {Proceedings of the Network and Distributed System Security Symposium},
  year      = {2021},
  publisher = {Internet Society},
  doi       = {10.14722/ndss.2021.24416}
}

@inproceedings{kellogg2021rlc,
  title     = {Lightweight and Modular Resource Leak Verification},
  author    = {Kellogg, Martin and Shadab, Narges and Sridharan, Manu and Ernst, Michael D.},
  booktitle = {Proceedings of the 29th ACM Joint Meeting on European Software Engineering Conference and Symposium on the Foundations of Software Engineering},
  pages     = {181--192},
  year      = {2021},
  publisher = {Association for Computing Machinery},
  doi       = {10.1145/3468264.3468576}
}

@article{shadab2023inference,
  title     = {Inference of Resource Management Specifications},
  author    = {Shadab, Narges and Gharat, Pritam and Tiwari, Shrey and Ernst, Michael D. and Kellogg, Martin and Lahiri, Shuvendu K. and Lal, Akash and Sridharan, Manu},
  journal   = {Proceedings of the ACM on Programming Languages},
  volume    = {7},
  number    = {OOPSLA2},
  pages     = {1705--1728},
  year      = {2023},
  doi       = {10.1145/3622858}
}

@article{llift,
  title     = {Enhancing Static Analysis for Practical Bug Detection: An {LLM}-Integrated Approach},
  author    = {Li, Haonan and Hao, Yu and Zhai, Yizhuo and Qian, Zhiyun},
  journal   = {Proceedings of the ACM on Programming Languages},
  volume    = {8},
  number    = {OOPSLA1},
  pages     = {474--499},
  year      = {2024},
  doi       = {10.1145/3649828}
}

@inproceedings{li2024interprocedural,
  title     = {On the Effectiveness of Function-Level Vulnerability Detectors for Inter-Procedural Vulnerabilities},
  author    = {Li, Zhen and Wang, Ning and Zou, Deqing and Li, Yating and Zhang, Ruqian and Xu, Shouhuai and Zhang, Chao and Jin, Hai},
  booktitle = {Proceedings of the IEEE/ACM 46th International Conference on Software Engineering},
  year      = {2024},
  publisher = {ACM},
  doi       = {10.1145/3597503.3639218}
}

@article{spectre,
  title   = {Spectre: Automated Aliasing Specifications Generation for Library {APIs} with Fuzzing},
  author  = {Kan, Shuangxiang and Li, Yuekang and He, Weigang and Xing, Zhenchang and Zhu, Liming and Sui, Yulei},
  journal = {ACM Transactions on Software Engineering and Methodology},
  year    = {2025}
}

@inproceedings{specguru,
  title     = {{SpecGuru}: Hierarchical {LLM}-Driven {API} Points-to Specification Generation with Self-Validation},
  author    = {Kan, Shuangxiang and Li, Yuekang and Cheng, Xiao and Sui, Yulei},
  booktitle = {Proceedings of the IEEE/ACM 48th International Conference on Software Engineering},
  year      = {2026},
  publisher = {ACM},
  doi       = {10.1145/3744916.3773209}
}

@inproceedings{cobot,
  title     = {{CoBOT}: Static {C/C++} Bug Detection in the Presence of Incomplete Code},
  author    = {Gao, Qing and Ma, Sen and Shao, Sihao and Sui, Yulei and Zhao, Guoliang and Ma, Luyao and Ma, Xiao and Duan, Fuyao and Deng, Xiao and Zhang, Shikun and Chen, Xianglong},
  booktitle = {Proceedings of the 26th Conference on Program Comprehension},
  pages     = {385--388},
  year      = {2018},
  publisher = {ACM},
  doi       = {10.1145/3196321.3196367}
}

@inproceedings{uafl,
  title     = {Typestate-Guided Fuzzer for Discovering Use-after-Free Vulnerabilities},
  author    = {Wang, Haijun and Xie, Xiaofei and Li, Yi and Wen, Cheng and Li, Yuekang and Liu, Yang and Qin, Shengchao and Chen, Hongxu and Sui, Yulei},
  booktitle = {Proceedings of the ACM/IEEE 42nd International Conference on Software Engineering},
  pages     = {999--1010},
  year      = {2020},
  publisher = {ACM},
  doi       = {10.1145/3377811.3380386}
}

@inproceedings{ren2020apimisuse,
  title     = {{API}-Misuse Detection Driven by Fine-Grained {API}-Constraint Knowledge Graph},
  author    = {Ren, Xiaoxue and Ye, Xinyuan and Xing, Zhenchang and Xia, Xin and Xu, Xiwei and Zhu, Liming and Sun, Jianling},
  booktitle = {Proceedings of the 35th IEEE/ACM International Conference on Automated Software Engineering},
  pages     = {461--472},
  year      = {2020},
  publisher = {ACM},
  doi       = {10.1145/3324884.3416551}
}

@inproceedings{memlock,
  title     = {{MemLock}: Memory Usage Guided Fuzzing},
  author    = {Wen, Cheng and Wang, Haijun and Li, Yuekang and Qin, Shengchao and Liu, Yang and Xu, Zhiwu and Chen, Hongxu and Xie, Xiaofei and Pu, Geguang and Liu, Ting},
  booktitle = {Proceedings of the ACM/IEEE 42nd International Conference on Software Engineering},
  pages     = {765--777},
  year      = {2020},
  publisher = {ACM},
  doi       = {10.1145/3377811.3380396}
}

@article{deepfwi,
  title   = {{DeepFWI}: Identifying Bug-Sensitive Warnings With Multi-Modal Code-Warning Semantics},
  author  = {Liu, Han and Zhang, Jian and Zhang, Cen and Zhang, Xiaohan and Li, Kaixuan and Chen, Sen and Lin, Shang-Wei and Chen, Yixiang and Li, Xinghua and Liu, Yang},
  journal = {IEEE Transactions on Software Engineering},
  volume  = {52},
  number  = {5},
  pages   = {1756--1772},
  year    = {2026},
  doi     = {10.1109/TSE.2026.3678424}
}

@article{untrustvul,
  title   = {{UntrustVul}: Automated Untrustworthy Alert Identification in Vulnerability Detection Models},
  author  = {Tung, Lam Nguyen and Du, Xiaoning and Neelofar, Neelofar and Aleti, Aldeida},
  journal = {IEEE Transactions on Software Engineering},
  volume  = {52},
  number  = {8},
  pages   = {2335--2353},
  year    = {2026},
  doi     = {10.1109/TSE.2026.3693636}
}

@inproceedings{cognixshield,
  title     = {{CognixShield}: {PoV}-Guided Vulnerable {API} Usage Detection in Large Codebases via {LLMs}},
  author    = {Fu, Quanzhi and Wang, Lingxiang and Song, Wenjia and Deng, Gelei and Liu, Yi and Williams, Dan and Zhang, Ying},
  booktitle = {20th International Symposium on Empirical Software Engineering and Measurement},
  series    = {LIPIcs},
  volume    = {394},
  pages     = {1:1--1:21},
  year      = {2026},
  publisher = {Schloss Dagstuhl -- Leibniz-Zentrum f{\"u}r Informatik},
  doi       = {10.4230/LIPIcs.ESEM.2026.1}
}

@inproceedings{yan2017typestate,
  title     = {Machine-Learning-Guided Typestate Analysis for Static Use-After-Free Detection},
  author    = {Yan, Hua and Sui, Yulei and Chen, Shiping and Xue, Jingling},
  booktitle = {Proceedings of the 33rd Annual Computer Security Applications Conference},
  pages     = {42--54},
  year      = {2017},
  publisher = {ACM},
  doi       = {10.1145/3134600.3134620}
}

% ---- Author biographies ----
% IEEE Computer Society journals print biographies in the final version.
% TODO: fill in and un-comment; use IEEEbiography with a photo file instead of
% IEEEbiographynophoto if photos are available. Omitted in anonymous mode.
\ifanonymous\else
% \begin{IEEEbiographynophoto}{Xueli Sun}
% TODO: biography.
% \end{IEEEbiographynophoto}
%
% \begin{IEEEbiographynophoto}{Shuangxiang Kan}
% TODO: biography.
% \end{IEEEbiographynophoto}
%
% \begin{IEEEbiographynophoto}{Weibei Fan}
% TODO: biography.
% \end{IEEEbiographynophoto}
%
% \begin{IEEEbiographynophoto}{Zhenjiang Dong}
% TODO: biography.
% \end{IEEEbiographynophoto}
\fi

\end{document}